\documentclass[%
 reprint,
 amsmath,amssymb,
 aps,
pre,
floatfix,
]{revtex4-2}

\usepackage{graphicx}
\usepackage{dcolumn}
\usepackage{bm}
\usepackage{multirow}
\usepackage{array}

\usepackage[colorlinks=true,bookmarks=false,citecolor=blue,urlcolor=blue]{hyperref}

\begin{document}

\title{Helicity-resolved band structure of one-dimensional chiral photonic crystals: \\ 
Hill, Mathieu, and Kronig--Penney formulations}

\author{Vladimir R. Tuz}
\email{tvr@rian.kharkov.ua}
\affiliation{School of Radiophysics, Biomedical Electronics and Computer Systems, V.~N.~Karazin Kharkiv National University, 4, Svobody Square, Kharkiv 61022, Ukraine} 

\date{\today}

\begin{abstract}
We develop a unified analytical framework for electromagnetic wave propagation in one-dimensional chiral photonic crystals with periodically varying constitutive parameters. Starting from Maxwell's equations in bi-isotropic media, a helicity-resolved transfer-matrix formulation is derived and shown to decouple into independent circularly polarized sectors at normal incidence. By means of a generalized Liouville transformation, the vector Maxwell system is rigorously reduced to scalar Hill equations with an identical, chirality-independent effective potential for both circular polarizations. In the weak-modulation regime, these equations reduce to Mathieu-type equations, allowing the photonic stop bands to be characterized analytically. An exact Bloch dispersion relation is obtained for a two-layer periodic chiral stack, and a gauge-covariant electromagnetic extension of the Kronig--Penney model is developed. We demonstrate that spatially varying chirality contributes a helicity-dependent phase to the physical Bloch wave numbers without modifying the stop-band frequencies or widths at normal incidence. In particular, alternating chirality with zero spatial average produces no helicity-dependent band splitting, although local phase variations persist within each unit cell. The resulting framework establishes explicit connections between chiral photonic crystals, classical periodic differential equations, and solid-state band theory, providing a consistent description of Bloch dispersion and polarization conversion in stratified chiral media.
\end{abstract}



\maketitle

\section{\label{intr}Introduction}

One-dimensional photonic crystals (1D PCs) constitute the simplest class of periodic optical media and serve as a fundamental platform for studying electromagnetic wave propagation in structured materials \cite{Brillouin_book_1953, Yeh_book_1988, sakoda2005optical}. When chirality is incorporated into such systems, the resulting one-dimensional chiral photonic crystals exhibit a variety of polarization-dependent phenomena that have no direct analogue in achiral layered structures \cite{Bassiri_JOSAA_1988, Jaggard_IEEE_1989, Jaggard_JOSAA_1992, Lekner_1996}. These phenomena include circular birefringence, optical activity, polarization-dependent transmission and reflection, and nontrivial Bloch phase accumulation. The underlying physical mechanisms and spectral characteristics of these effects have been investigated in detail for both perfectly periodic structures and systems containing defects \cite{Flood_IEEE_1994, Slepyan_PhysRevE_1995, Flood_JOSAA_1996, Kopp_PhysRevLett_2002, Kopp_PQE_2003, Chen_PhysRevE_2005, Gevorgyan_PhysRevE_2007, Tuz_JOSAA_2008, Tuz_JOSAA_2009, Tuz_JOSAB_2009_1}, as well as for quasi-periodic and disordered multilayer configurations \cite{Wang_OQE_2008, Tuz_JOSAB_2009_2, Tuz_JMO_2010, Tuz_JOA_2009}. In recent years, renewed interest in one-dimensional chiral photonic crystals has been driven by advances in metamaterials, topological photonics, and spin-dependent light-matter interactions, where the control of helicity-resolved Bloch modes and polarization-selective band structures plays a central role \cite{Zhang_PhysRevResearch_2021, Hou_PhysRevA_2021, Zeng_2023, Zhang_OptCommun_2025}.

Chirality in electromagnetic media is commonly described by bi-isotropic (Pasteur) constitutive relations, in which the electric and magnetic fields are coupled through a chirality parameter \cite{Lindell_1994}. In a stratified chiral medium with periodic modulation along a single spatial direction, right- and left-circularly polarized (RCP/LCP) waves become the natural eigenmodes for propagation along the periodic axis. Importantly, these two helicity states experience the periodic structure differently, leading to polarization-selective dispersion and transmission characteristics.

The theoretical description of wave propagation in one-dimensional chiral photonic crystals can be approached from several complementary perspectives. A direct and widely used method is the transfer-matrix method \cite{Wang_PhysRevE_2021, mackay2020transfer}, which treats the structure as a sequence of homogeneous layers and relates the electromagnetic fields across interfaces through continuity conditions. This approach is exact for piecewise-constant multilayer systems and provides direct access to transmission spectra and reflection coefficients. In the periodic case, the transfer matrix over a single unit cell yields the Bloch dispersion relation via its eigenvalues.

An alternative and more analytical approach is based on Bloch-wave theory, which exploits the periodicity of the medium to express the electromagnetic fields as Bloch modes \cite{Kim_EPL_2004, Kim_WRCM_2006}. In this framework, Maxwell’s equations reduce to coupled wave equations with periodic coefficients, leading naturally to the formation of photonic band gaps at the Brillouin-zone boundaries. For chiral media, the Bloch waves corresponding to RCP and LCP polarizations generally acquire different phases and coupling strengths, reflecting the intrinsic handedness of the medium.

In the continuous-medium limit, the scalar wave equations governing electromagnetic wave propagation in one-dimensional photonic crystals reduce to Hill-type differential equations with periodic coefficients \cite{Yeh_IEEE_1965, Tamir_IEEE_1964, Casey_IEEE_1972, Morozov_2011, Morozov_2015, Caffrey_JOSAB_2016, Ibrahim_JOSAB_2018, Tuz_JPhys_2026}. These equations provide a unified framework for describing band formation and spectral stability in periodically modulated systems \cite{magnus1966hill, eastham1973spectral, richards2012analysis}. Under the additional assumption of weak and smooth periodic modulation, the Hill equation further simplifies to the well-known Mathieu equation \cite{mclachlan1947theory, Brimacombe_SIAM_2021}, enabling analytical insight into band-gap formation, resonance conditions, and photonic band-gap widths. The application of this approach to chiral multilayered media has been discussed in Ref.~\cite{Vetrov_2020}.

For piecewise-periodic structures, the problem bears a close resemblance to the Kronig--Penney model of solid-state physics \cite{Kronig_rspa_1931}, where a periodic array of potential barriers leads to the formation of electronic bands. In the photonic context, the Kronig--Penney-type description emerges naturally within the transfer-matrix formalism and provides an intuitive picture of photonic band gaps as arising from multiple Bragg reflections \cite{Stancil_AO_1996, Mishra_PhysRevB_2003, Szmulowicz_PhysRevB_2005, Henriques_PhysRevA_2020}. The inclusion of chirality enriches this analogy by introducing helicity-dependent coupling, producing helicity-dependent shifts of the Bloch wave numbers for right- and left-circularly polarized waves.

In this work, we develop a rigorous analytical framework for wave propagation in stratified chiral media by combining a first-order transfer-matrix formulation with a helicity-resolved reduction to second-order Hill equations. In contrast to conventional treatments based on coupled field components \cite{Berreman_JOSA_1972}, this formulation diagonalizes the Maxwell system at normal incidence and enables an exact mapping onto two scalar periodic equations with a common, chirality-independent effective potential. The helicity dependence is retained through a gauge-like phase transformation that determines the physical Bloch wave numbers. For piecewise-constant material parameters, the resulting formulation provides exact electromagnetic interface conditions and establishes a connection with a gauge-covariant extension of the Kronig--Penney model, in which periodic dielectric scattering and chirality-dependent phase accumulation are explicitly separated. This unified perspective connects transfer-matrix, Hill/Mathieu, and Kronig--Penney descriptions within a single framework.

The formulation provides several insights. It separates the effects of dielectric and magnetic inhomogeneity from those of spatially varying chirality, demonstrating that chirality discontinuities do not independently induce backscattering or modify photonic stop bands at normal incidence. Instead, the mean chirality produces opposite shifts of the Bloch wave numbers for the two circularly polarized components, while alternating chirality with zero spatial average leaves their Bloch spectra identical. In the weak-modulation regime, the Hill equation reduces to a Mathieu-type equation, establishing a direct analytical bridge between continuously modulated and layered chiral photonic crystals. Beyond reproducing known results, the gauge-covariant formulation clarifies the symmetry properties of the underlying spectral problem and provides a consistent basis for applying Floquet theory to periodic chiral media.

The principal contribution of this work is the derivation of a gauge-covariant electromagnetic extension of the Kronig--Penney model for one-dimensional isotropic chiral media. Starting directly from Maxwell's equations, we establish an exact correspondence between helicity-resolved wave propagation in a periodically modulated chiral medium and a scalar Kronig--Penney problem supplemented by a helicity-dependent gauge field. This formulation yields an explicit Bloch dispersion relation that separates the contributions of dielectric scattering and magnetoelectric coupling. In particular, we demonstrate that spatially varying chirality modifies the Bloch phase without changing the underlying stop-band frequencies at normal incidence, and that chirality discontinuities do not constitute independent delta-function scattering potentials. The Hill and Mathieu reductions provide complementary analytical descriptions and establish the connection between continuously modulated, layered, and singular periodic chiral structures.


\section{\label{sec:derivation}Basic Equations Derivation}

In this section, we formulate the problem within a first-order transfer-matrix framework, analogous to the Berreman method \cite{Berreman_JOSA_1972}, in order to account for the spatial variation of the material parameters along the stratification axis. By transforming to a helicity basis, we show that under normal incidence, the system decouples into independent circularly polarized modes. This formulation enables a systematic reduction of the vector Maxwell equations to a scalar second-order Hill equation and, in the weak-modulation limit, to a Mathieu-type equation. Together, these reductions provide a versatile analytical framework for characterizing the photonic band structure and the helicity-dependent dispersion properties of periodic chiral media.


\subsection{Helicity-Resolved Transfer-Matrix Formulation}

In what follows, we consider a stratified chiral medium in which the material parameters $\varepsilon(z)$, $\mu(z)$, and the chirality parameter $\kappa(z)$ vary only along the $z$-axis. The medium is assumed to be linear and source-free.

In Gaussian units, Maxwell’s equations in the absence of sources are
\begin{equation}\label
{eq:Maxwell_1}
\nabla\times\mathbf{E} = -\frac{1}{c}\frac{\partial\mathbf{B}}{\partial t}, \qquad
\nabla\times\mathbf{H} = \frac{1}{c}\frac{\partial\mathbf{D}}{\partial t},
\end{equation}
\begin{equation}
\label{eq:Maxwell_2}
\nabla\cdot\mathbf{D} = 0, \qquad\qquad
\nabla\cdot\mathbf{B} = 0,
\end{equation}
where $c$ is the speed of light in vacuum. We consider time-harmonic fields with angular frequency $\omega$ and time dependence $\exp(-i\omega t)$.

For a chiral (bi-isotropic) medium, the constitutive relations take the form \cite{Lindell_1994}
\begin{equation}
\begin{split}
\mathbf{D}(z,t) &= \varepsilon(z)\mathbf{E}(z,t) +
i\kappa(z)\mathbf{H}(z,t),\\[4pt]
\mathbf{B}(z,t) &= \mu(z)\mathbf{H}(z,t)
- i\kappa(z)\mathbf{E}(z,t).
\end{split}
\end{equation}

Because the structure is homogeneous in the transverse directions, the electromagnetic fields are assumed to have plane-wave dependence in the $x$-$y$ plane,
\begin{equation}
\mathbf{E},\mathbf{H}
\sim
\exp\big[-i(k_x x + k_y y)\big],
\end{equation}
where $k_x$ and $k_y$ are the conserved transverse wavevector components. Consequently, spatial derivatives with respect to $x$ and $y$ reduce to multiplication by $-ik_x$ and $-ik_y$, respectively, and only derivatives with respect to $z$ remain explicit.

Introducing $k=\omega/c$, Maxwell’s curl equations reduce to a coupled system for the transverse and longitudinal field components.
\begin{align}
-\frac{\mathrm{d} E_y}{\mathrm{d}z} - i k_y E_z &= i k \Big[\mu(z) H_x-i\kappa(z)E_x\Big], \label{eq:m1}\\[4pt]
\frac{\mathrm{d}E_x}{\mathrm{d}z} + i k_x E_z &= i k \Big[\mu(z) H_y-i\kappa(z)E_y\Big], \label{eq:m2}\\[4pt]
-\frac{\mathrm{d}H_y}{\mathrm{d}z} - i k_y H_z &= -i k \Big[\varepsilon(z) E_x+i\kappa(z)H_x\Big], \label{eq:e1} \\[4pt]
\frac{\mathrm{d}H_x}{\mathrm{d}z} + i k_x H_z &= -i k \Big[\varepsilon(z) E_y+i\kappa(z)H_y\Big], \label{eq:e2}
\end{align}

The remaining curl equations yield algebraic relations for the longitudinal field components $E_z$ and $H_z$, which can be written in a matrix form as
\begin{equation}
\begin{pmatrix}
k\kappa(z) & ik\mu(z)\\[6pt]
-ik\varepsilon(z) & k\kappa(z)
\end{pmatrix}   
\begin{pmatrix}
E_z\\[6pt]
H_z
\end{pmatrix}=
\begin{pmatrix}
i k_y E_x - i k_x E_y\\[6pt]
i k_y H_x - i k_x H_y
\end{pmatrix},
\end{equation}

Solving this system yields explicit expressions for the longitudinal field components:
\begin{align}
E_z=-\frac{k}{\eta^2}\Big[\mu(z)(k_y H_x - k_x H_y)+i\kappa(z)(k_y E_x - k_x E_y)\Big],\label{eq:m3}\\ 
H_z=\frac{k}{\eta^2}\Big[\varepsilon(z)(k_y E_x - k_x E_y)-i\kappa(z)(k_y H_x - k_x H_y)\Big],\label{eq:e3}  
\end{align}
where
\begin{equation}
\eta^2=k^2\Big[\varepsilon(z)\mu(z)-\kappa^2(z)\Big].
\end{equation}

Substituting equations \eqref{eq:m3} and \eqref{eq:e3} into equations \eqref{eq:m1}-\eqref{eq:e2} yields a closed system of first-order differential equations for the tangential field components,
\begin{equation}
\frac{\mathrm{d}\Psi(z)}{\mathrm{d}z}=ik\mathcal{M}(z)\Psi(z),
\label{eq:Cauchy}
\end{equation}
where $\Psi=[E_x,E_y,H_x,H_y]^T$ and the superscript $T$ denotes the transpose. The $4\times4$ transfer matrix $\mathcal{M}(z)$ is given explicitly by
\begin{widetext}
\begin{equation}
\mathcal{M}(z)=\frac{1}{\eta^2}
\begin{pmatrix}
i\kappa k_xk_y & -i\kappa(k_x^2+\eta^2) & \mu k_xk_y & -\mu(k_x^2-\eta^2)\\[6pt]
i\kappa(k_y^2+\eta^2) & -i\kappa k_xk_y & \mu(k_y^2-\eta^2) & -\mu k_xk_y \\[6pt]
-\varepsilon k_xk_y & \varepsilon(k_x^2-\eta^2) & i\kappa k_xk_y & -i\kappa(k_x^2+\eta^2) \\[6pt]
-\varepsilon(k_y^2-\eta^2) & \varepsilon k_xk_y & i\kappa(k_y^2+\eta^2) & -i\kappa k_xk_y
\end{pmatrix}.
\label{eq:berreman_matrix}
\end{equation}
\end{widetext}

The resulting system \eqref{eq:Cauchy}, supplemented with appropriate initial conditions, constitutes a standard Cauchy problem \cite{Jakubovich_1975}. In optical systems, this formulation is closely related to the Berreman differential-matrix method \cite{Berreman_JOSA_1972}, which provides a systematic framework for wave propagation in stratified media. The technique naturally accommodates spatially varying material parameters and enables efficient calculation of reflection, transmission, and dispersion properties of layered optical structures \cite{Oldano_PhysRevA_1989, John_PhysRevE_1995, Lakhtakia_rspa_1995, Yin_1998, Abdulhalim_1999, Schubert_2001, Tuz_JO_2010, Faryad_2014, Passler_2017}.

In chiral media, we adopt the convention for circular polarization in which the polarization state is defined as viewed in the direction of wave propagation, i.e., with the wave traveling away from the observer. For the chosen time dependence and propagation along the $+z$ direction, the right- and left-hand circularly polarized field components are defined as
\begin{equation}
E_\pm = \frac{E_x \mp i E_y}{\sqrt{2}},
\qquad
H_\pm = \frac{H_x \mp i H_y}{\sqrt{2}},
\label{eq:circular}
\end{equation}
where the `$+$' and `$-$' subscripts denote right-hand and left-hand circular polarization, respectively.

Defining the helicity-state vector $\boldsymbol{\Phi} = [E_+, E_-, H_+, H_-]^T$, the transformation from the Cartesian basis $\boldsymbol{\Psi}$ to the circularly polarized basis $\boldsymbol{\Phi}$ is defined by the linear relation $\boldsymbol{\Psi}=\mathcal{C}\boldsymbol{\Phi}$, where the transformation matrix  and its inverse  are given by:
\begin{equation}
\mathcal{C} = \frac{1}{\sqrt{2}} \begin{pmatrix} 
1 & 1 & 0 & 0 \\[4pt]
i & -i & 0 & 0 \\[4pt]
0 & 0 & 1 & 1 \\[4pt] 
0 & 0 & i & -i \end{pmatrix}, ~~
\mathcal{C}^{-1} = \frac{1}{\sqrt{2}}
\begin{pmatrix} 
1 & -i & 0 & 0 \\[4pt]
1 & i & 0 & 0 \\[4pt]
0 & 0 & 1 & -i \\[4pt]
0 & 0 & 1 & i \end{pmatrix}.
\end{equation}

Applying this transformation yields the evolution equation in the helicity basis,
\begin{equation}
\frac{\mathrm{d}\boldsymbol{\Phi}(z)}{\mathrm{d}z} =ik \mathcal{M}_\mathrm{CP}(z) \boldsymbol{\Phi}(z),
\label{eq:ODE_CP}
\end{equation}
where the new transfer matrix is obtained via the similarity transformation $\mathcal{M}_\mathrm{CP} = \mathcal{C}^{-1} \mathcal{M} \mathcal{C}$. The elements of $\mathcal{M}_\mathrm{CP}$ are:
\begin{widetext}
\begin{equation}
\mathcal{M}_\mathrm{CP}(z) = \frac{1}{2\eta^2} \begin{pmatrix}
\kappa(k_\bot^2+2\eta^2) & -\kappa(k_x-ik_y)^2 & -i\mu(k_\bot^2-2\eta^2) & i\mu(k_x-ik_y)^2 \\[6pt]
\kappa(k_x+ik_y)^2 & -\kappa(k_\bot^2 + 2\eta^2) & -i\mu(k_x+ik_y)^2 & i\mu(k_\bot^2-2\eta^2) \\[6pt]
i\varepsilon(k_\bot^2-2\eta^2) & -i\varepsilon(k_x-ik_y)^2 & \kappa(k_\bot^2 + 2\eta^2) & -\kappa(k_x-ik_y)^2 \\[6pt]
i\varepsilon(k_x+ik_y)^2 & -i\varepsilon(k_\bot^2-2\eta^2) & \kappa(k_x+ik_y)^2 & -\kappa(k_\bot^2 + 2\eta^2)
\end{pmatrix},
\label{eq:mcp}
\end{equation}
\end{widetext}
where $k_\bot^2=k_x^2+k_y^2$ is the squared transverse wavevector. The resulting $4\times 4$ matrix \eqref{eq:mcp} shows that, in the general case $k_x \neq 0$ and $k_y \neq 0$, the system is not block-diagonal in the helicity (circular polarization) basis, and right- and left-handed components are therefore coupled. This coupling is basis-dependent: while in achiral isotropic media one can introduce a TE/TM basis that decouples the problem at oblique incidence, in chiral media the constitutive relations intrinsically mix electric and magnetic fields, and no simple polarization basis generally leads to a complete decoupling into independent scalar modes. Consequently, helicity is not a conserved quantity for oblique propagation in stratified chiral media, and circular polarization is generally not preserved, leading to helicity mixing as the wave propagates through the layered structure.


\subsection{Circular Eigenwaves}

For the case of normal incidence ($k_x=k_y=0$), the matrix $\mathcal{M}_{\mathrm{CP}}$ becomes block diagonal, and the two helicity sectors decouple:
\begin{equation}
\frac{\mathrm{d}}{\mathrm{d}z}
\begin{pmatrix}
E_\pm \\[6pt] 
H_\pm
\end{pmatrix} = ik
\begin{pmatrix}
\pm \kappa(z) & \pm i\mu(z) \\[6pt]
\mp i\varepsilon(z) & \pm \kappa(z)
\end{pmatrix}
\begin{pmatrix}
E_\pm \\[6pt]
H_\pm
\end{pmatrix}.
\label{eq:CP}
\end{equation}

This decoupling reflects the fact that right- and left-handed circularly polarized waves constitute independent eigenmodes in a homogeneous chiral medium, each experiencing different propagation conditions.

To verify consistency with standard results, consider a homogeneous medium with constant parameters $\varepsilon$, $\mu$, $\kappa$. Seeking plane-wave solutions $\sim \exp(i\beta z)$, Eq.~\eqref{eq:CP} yields the eigenvalue problem
\begin{equation}
\beta
\begin{pmatrix}
E_\pm \\
H_\pm
\end{pmatrix}=
k
\begin{pmatrix}
\pm \kappa & \pm i\mu \\
\mp i\varepsilon & \pm \kappa
\end{pmatrix}
\begin{pmatrix}
E_\pm \\
H_\pm
\end{pmatrix}.    
\end{equation}

The dispersion relation follows from
\begin{equation}
\det
\begin{pmatrix}
k(\pm \kappa) - \beta & \pm ik\mu \\
\mp ik\varepsilon & k(\pm \kappa) - \beta
\end{pmatrix}
= 0,
\end{equation}
which yields
\begin{equation}
\bigl(\beta \mp k\kappa\bigr)^2 = k^2 \varepsilon \mu.
\end{equation}

Solving for $\beta$ and selecting the forward-propagating solutions, we obtain
\begin{equation}
\beta_\pm = k\left(\sqrt{\varepsilon\mu} \pm \kappa\right),
\label{eq:propag}
\end{equation}
which coincide with the standard circular eigenwave propagation constants in a Pasteur medium \cite{Lindell_1994}.

The propagation constants can be expressed as
\begin{equation}
\beta_\pm = k n_\pm, \qquad n_\pm = \sqrt{\varepsilon\mu} \pm \kappa,
\end{equation}
where $n_\pm$ are the effective refractive indices for the two circular polarizations, demonstrating circular birefringence in the medium.


\subsection{\label{sec:reduction}Reduction to Hill's Equation}

To obtain a scalar wave equation for the helicity-resolved electric field components $E_\pm$, we henceforth specialize to the case of normal incidence \eqref{eq:CP}. In this limit, the two helicity sectors decouple, and helicity is conserved, allowing the reduction of the coupled first-order system \eqref{eq:ODE_CP} to independent scalar equations. The general case of oblique propagation, which leads to a coupled matrix-valued Hill equation due to helicity mixing, is discussed in Appendix~\ref{app:oblique}. 

Solving the first equation of \eqref{eq:CP} for $H_\pm$ and differentiating with respect to $z$ gives
\begin{align}
H_\pm &= \mp \frac{1}{k\mu(z)}\left(\frac{\mathrm{d}E_\pm}{\mathrm{d}z} \mp i k \kappa(z) E_\pm \right),
\\[4pt]
\frac{\mathrm{d}H_\pm}{\mathrm{d}z}
&= \mp \frac{1}{k}
\frac{\mathrm{d}}{\mathrm{d}z}\left[\frac{1}{\mu(z)}\left(\frac{\mathrm{d}E_\pm}{\mathrm{d}z} \mp i k \kappa(z) E_\pm\right)\right].
\end{align}

Substituting these expressions into the second equation of \eqref{eq:CP} and applying the product rule yields a second-order differential equation for $E_\pm$:
\begin{equation}
\begin{split}
E_\pm^{\prime\prime} + \Bigg[\mp 2i\kappa(z)k &- \frac{\mu^\prime(z)}{\mu(z)}\Bigg]E_\pm^\prime +\Bigg\{k^2\Big[\varepsilon(z)\mu(z)-\kappa^2(z)\Big]\Bigg.\\
&\Bigg.\mp i\kappa^\prime(z)k \pm i\kappa(z)k\frac{\mu^\prime(z)}{\mu(z)}\Bigg\}E_\pm=0,
\end{split}
\label{eq:diff_step}
\end{equation}
where primes denote derivatives with respect to $z$. The equation explicitly contains derivatives of the permeability $\mu'(z)$ and the chirality parameter $\kappa'(z)$, accounting for their spatial variations. However, as demonstrated below, the chirality-dependent terms can be eliminated exactly by a suitable phase transformation, indicating that spatial modulation of chirality does not independently produce backscattering at normal incidence in the considered isotropic chiral medium.

To cast Eq.~\eqref{eq:diff_step} into the canonical form of Hill’s equation, the first-derivative term must be eliminated. This is achieved by a generalized Liouville transformation \cite{Kravchenko_2016},
\begin{equation}
E_\pm(z) = \sqrt{\mu(z)}\,\exp\left(\pm i k \int_{0}^{z} \kappa(\zeta)\,\mathrm{d}\zeta \right)\psi_\pm(z).
\label{eq:Liouville_full}
\end{equation}

The prefactor $\sqrt{\mu(z)}$ eliminates the contribution associated with the spatial variation of permeability, analogous to the standard Liouville reduction for electromagnetic waves in inhomogeneous isotropic media \cite{Casey_IEEE_1972}. The exponential factor accounts for the helicity-dependent phase accumulated during propagation through the chiral medium. Importantly, this transformation separates the effects of chirality from those of conventional dielectric and magnetic inhomogeneity.

Substitution of Eq.~\eqref{eq:Liouville_full} into Eq.~\eqref{eq:diff_step} leads to an exact cancellation of the first-derivative terms and all explicit contributions involving $\kappa(z)$ and its derivatives (see Appendix~\ref{app:derivation_Q}). Consequently, both circularly polarized field components are governed by the same canonical Hill equation,
\begin{equation}
\frac{\mathrm{d}^2\psi_\pm(z)}{\mathrm{d}z^2} + Q(z)\,\psi_\pm(z) = 0,
\label{eq:Hill_canonical_full}
\end{equation}
with the effective periodic potentials
\begin{equation}
Q(z)=
k^2\varepsilon(z)\mu(z)
+
\frac{1}{2}\frac{\mu^{\prime\prime}(z)}{\mu(z)}-\frac{3}{4}
\left[
\frac{\mu^\prime(z)}{\mu(z)}
\right]^2.
\label{eq:potential}
\end{equation}

An important consequence of Eq.~\eqref{eq:potential} is that the effective periodic potential is independent of the chirality parameter $\kappa(z)$. Thus, at normal incidence, the two helicity-resolved envelope functions satisfy identical differential equations, while their corresponding physical electric fields differ by helicity-dependent phase factors. In particular, spatial modulation of chirality alone does not modify the underlying Hill spectrum or introduce additional photonic band gaps. Instead, chirality affects the Bloch phase accumulated over one period, as discussed below.

In the homogeneous limit, where $\varepsilon$, $\mu$, and $\kappa$
are constants, Eq.~\eqref{eq:Hill_canonical_full} reduces to
\begin{equation}
\frac{\mathrm{d}^2\psi_\pm}{\mathrm{d}z^2}
+k^2\varepsilon\mu\,\psi_\pm=0.
\end{equation}
For the forward-propagating solution,
\begin{equation}
\psi_\pm(z)\sim
\exp\left(ik\sqrt{\varepsilon\mu}\,z\right).
\end{equation}
Using Eq. \eqref{eq:Liouville_full}, the corresponding electric-field
components take the form
\begin{equation}
E_\pm(z)\sim
\exp\left[
ik\left(\sqrt{\varepsilon\mu}\pm\kappa\right)z
\right]=\exp\left(i\beta_\pm z\right),
\end{equation}
where $\beta_\pm$ is given by Eq.~\eqref{eq:propag}.


\subsection{Transformation to Mathieu's Equation}

In many physical realizations of periodically structured chiral media, such as cholesteric liquid crystals \cite{Gennes_1993} and chiral fiber Bragg gratings, periodic variations of the electromagnetic response arise along the propagation direction. The present model considers sinusoidal modulation of scalar constitutive parameters in an isotropic chiral medium. In the weak-modulation regime, the corresponding Hill equation reduces to the canonical Mathieu equation, enabling analytical characterization of photonic band gaps and helicity-dependent Bloch-wave dispersion.

We assume a weak periodic modulation of the material parameters,
\begin{equation}
\begin{split}
\varepsilon(z) &= \varepsilon_0 + \delta\varepsilon\cos(G z),\\[4pt]
\mu(z) &= \mu_0 + \delta\mu\cos(G z),\\[4pt]
\kappa(z) &= \kappa_0 + \delta\kappa\cos(G z),
\end{split}
\end{equation}
where $\delta\varepsilon$, $\delta\mu$, and $\delta\kappa$ denote the modulation amplitudes, $G=2\pi/\Lambda$ is the reciprocal-lattice vector, and $\Lambda$ is the modulation period. In the general case, we assume $|\delta\varepsilon|/|\varepsilon_0|\ll 1$ and $|\delta\mu|/|\mu_0|\ll 1$, retaining only terms linear in the modulation amplitudes. For constant permeability, however, the reduction to the Mathieu equation remains exact for sinusoidal permittivity modulation, irrespective of its amplitude.

The invariant potential \eqref{eq:potential} takes the form
\begin{equation}
Q(z)=Q_0+Q_1\cos(Gz),
\end{equation}
where
\begin{equation}
Q_0=k^2\varepsilon_0\mu_0,
\end{equation}
and
\begin{equation}
Q_1=
k^2\left(
\mu_0\delta\varepsilon
+\varepsilon_0\delta\mu
\right)
-\frac{G^2}{2}\frac{\delta\mu}{\mu_0}.
\end{equation}

Introducing the dimensionless coordinate 
\begin{equation}
\xi = \frac{Gz}{2}, \qquad \frac{\mathrm{d}^2}{\mathrm{d}z^2}= \left(\frac{G}{2}\right)^2\frac{\mathrm{d}^2}{\mathrm{d}\xi^2},  
\end{equation}
the Hill equation assumes the standard Mathieu form
\begin{equation}
\frac{\mathrm{d}^2\psi_\pm}{\mathrm{d}\xi^2}
+
\left[
a-2q\cos(2\xi)
\right]\psi_\pm=0,
\label{eq:Mathieu}
\end{equation}
with parameters
\begin{equation}
\begin{split}
a &= \frac{4k^2\varepsilon_0\mu_0}{G^2}, \\[4pt]
q &= -\frac{2}{G^2} \left[k^2\left(\mu_0\delta\varepsilon + \varepsilon_0\delta\mu\right) - \frac{G^2}{2}\frac{\delta\mu}{\mu_0}\right].
\end{split}
\end{equation}

Although the Mathieu parameters $a$ and $q$ are identical for the two circular polarizations, chirality enters the physical fields through the transformation \eqref{eq:Liouville_full}, and for the sinusoidally modulated chirality,
\begin{equation}
\int_0^z\kappa(\zeta)\,\mathrm{d}\zeta =
\kappa_0 z + \frac{\delta\kappa}{G}\sin(Gz),
\end{equation}
and hence
\begin{equation}
\begin{split}
E_\pm(z)&=\sqrt{\mu(z)}
\exp\left(\pm ik\kappa_0 z\right)\\
&\times
\exp\left[
\pm i\frac{k\delta\kappa}{G}\sin(Gz)
\right]
\psi_\pm(z).
\end{split}
\label{eq:Mathieu_chiral_solution}
\end{equation}
Thus, the periodic modulation of chirality produces a
helicity-dependent periodic phase modulation, whereas the mean
chirality $\kappa_0$ produces a helicity-dependent shift of the
Bloch wave number.

\begin{figure*}[t!]
\centering
\includegraphics[width=1.0\linewidth]{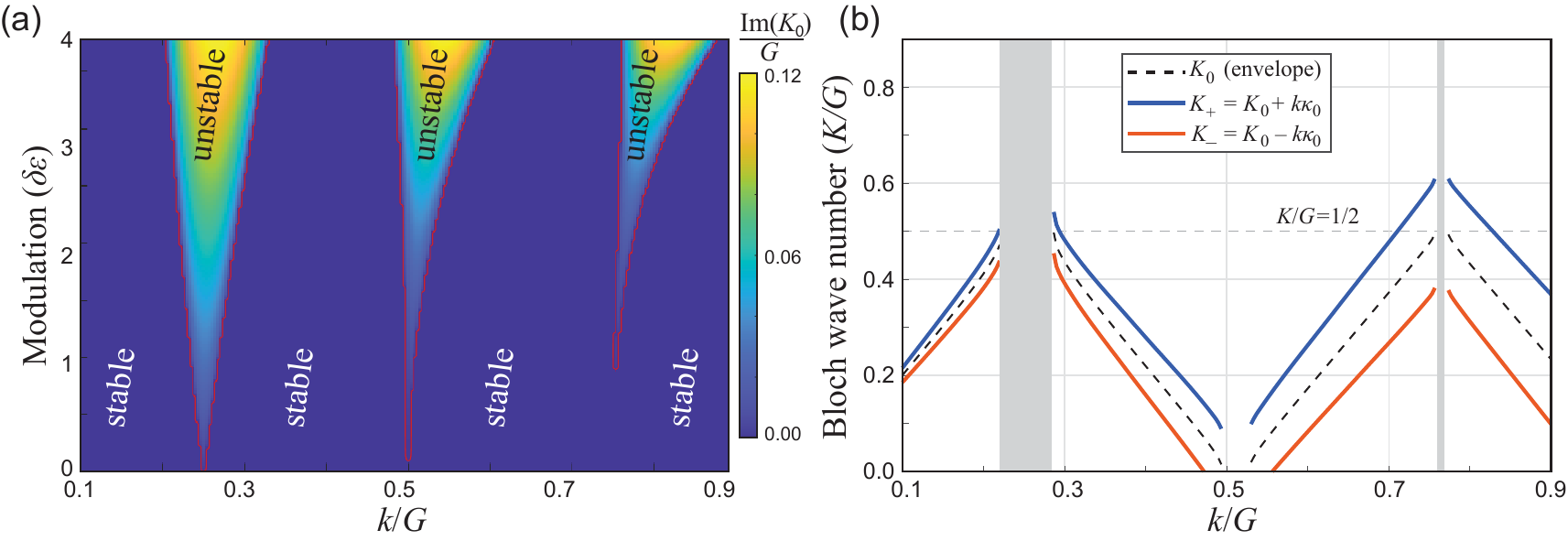}
\caption{Mathieu instability regions and chirality-induced Bloch-wave-number shifts in a periodically modulated isotropic chiral medium. (a) Mathieu instability diagram as a function of the normalized free-space wave number $k/G$ and permittivity modulation amplitude $\delta\varepsilon$, calculated for $\varepsilon_0=4$, $\mu_0=1$, and $\delta\mu=0$. The color scale represents the normalized spatial attenuation constant $|\operatorname{Im}K_0|/G$. Dark regions correspond to propagating Bloch solutions, whereas colored instability tongues indicate photonic stop bands. Red curves mark the corresponding band edges. The instability diagram is identical for both circular polarizations. (b) Real Bloch-wave-number branches illustrating the helicity-dependent shifts $K_\pm=K_0\pm k\kappa_0$ relative to the common envelope dispersion $K_0$ (dashed curve). The shaded vertical regions indicate common photonic stop bands. The horizontal dashed line marks the Brillouin-zone boundary $K/G=1/2$.}
\label{fig:tongues}
\end{figure*}

Although the envelope functions $\psi_\pm$ obey identical Mathieu equations, the physical electric fields retain a helicity-dependent phase factor, as shown in Eq.~\eqref{eq:Mathieu_chiral_solution}. To make this distinction explicit, consider a Floquet solution of the envelope equation,
\begin{equation}
\psi_\pm(z)=e^{iK_0z}u_\pm(z),
\qquad
u_\pm(z+\Lambda)=u_\pm(z).
\end{equation}
For periodic $\mu(z)$ and $\kappa(z)$, the corresponding electric fields satisfy
\begin{equation}
E_\pm(z+\Lambda)
=
e^{i(K_0\pm k\kappa_0)\Lambda}E_\pm(z).
\end{equation}
Thus, the physical Bloch wave numbers are
\begin{equation}
K_\pm=K_0\pm k\kappa_0
\quad (\mathrm{mod}\;G).
\label{eq:Mathieu_Bloch_shift}
\end{equation}

At first sight, the independence of the Mathieu instability boundaries from chirality may appear counterintuitive, since the refractive indices of the circularly polarized eigenwaves are $n_\pm=\sqrt{\varepsilon\mu}\pm\kappa$. However, Bragg reflection is governed by the phase mismatch between counterpropagating waves. In a fixed circular polarization basis, the chirality-dependent contributions to their signed wave numbers are identical and therefore cancel in the Bragg phase-matching condition. Consequently, the mean chirality shifts the physical Bloch wave numbers according to Eq.~\eqref{eq:Mathieu_Bloch_shift} without changing the stop-band frequencies, while its periodic modulation introduces only a helicity-dependent phase variation within each unit cell. This behavior follows directly from the Liouville transformation and is specific to the isotropic, reciprocal medium considered here at normal incidence.

For real-valued material parameters, the stable regions of the Mathieu equation correspond to bounded Floquet solutions with real Bloch wave numbers, whereas the instability regions correspond to complex Bloch wave numbers and exponentially growing or decaying spatial solutions. In a lossless periodic photonic structure, the latter represent photonic stop bands. Their boundaries are determined by the characteristic values of the Mathieu equation \cite{mclachlan1947theory, Abramowitz_Stegun_1964, Coisson_2009, Wilkinson_2018, Brimacombe_SIAM_2021}.

The stability properties of Eq.~\eqref{eq:Mathieu} are governed by the classical Mathieu stability diagram \cite{Kovacic_AMR_2018}. Figure~\ref{fig:tongues}(a) illustrates such a diagram for sinusoidal permittivity modulation with constant permeability ($\mu=1$). The dark regions correspond to stable Floquet solutions with real Bloch wave numbers, whereas the colored tongues represent instability regions characterized by a nonzero imaginary part of the Bloch wave number. In the electromagnetic interpretation, these instability regions correspond to photonic stop bands, within which the Bloch solutions exhibit exponential spatial growth or decay. The successive instability tongues originate from Bragg resonances of increasing order.

The central positions of the instability tongues are approximately determined by the resonance condition $a\approx m^2$, where $m=1,2,3,\ldots$ denotes the resonance order. In the weak-modulation limit, this condition gives
\begin{equation}
\frac{k}{G}\approx
\frac{m}{2\sqrt{\varepsilon_0\mu_0}}.
\label{eq:Mathieu_resonance}
\end{equation}
For the chosen parameters, the Mathieu parameter becomes $a=16(k/G)^2$, and the corresponding resonance positions are $k/G\approx m/4$. These positions are independent of both the mean chirality $\kappa_0$ and its modulation amplitude $\delta\kappa$.

The modulation parameter $q$ controls the opening and width of the instability regions. In particular, variations of $\delta\varepsilon$ and $\delta\mu$ modify the effective periodic potential and consequently alter the photonic band gaps. By contrast, variations of $\delta\kappa$ leave the Mathieu parameters unchanged. Therefore, the stability boundaries are invariant under changes in the amplitude or sign of the chirality modulation.

Figure~\ref{fig:tongues}(b) schematically illustrates the helicity-dependent displacement of the Bloch branches induced by the mean chirality. The underlying envelope dispersion $K_0$ is identical for both circular polarizations, while the physical Bloch wave numbers are shifted in opposite directions according to $K_\pm=K_0\pm k\kappa_0$. These shifts do not modify the Mathieu instability boundaries in the normalized frequency parameter $k/G$, but lead to distinct helicity-dependent Bloch phase advances across each unit cell.


\section{A two-layer chiral stack}

We now specialize the general formalism developed above to a one-dimensional periodic structure composed of two homogeneous chiral layers per unit cell. This configuration represents the simplest realization of a stratified chiral medium and serves as a direct electromagnetic analogue of the Kronig--Penney model.


\subsection{Exact Bloch Dispersion for Piecewise-Constant Media}
\label{sec:exact_bloch_layers}

The unit cell of the structure consists of two layers of thicknesses $d_1$ and $d_2$, with total period $\Lambda = d_1 + d_2$. Within each layer, the material parameters are constant and given by
\begin{equation}
\{\varepsilon(z),\mu(z),\kappa(z)\} =
\begin{cases}
\{\varepsilon_1,\mu_1,\kappa_1\}, & 0 < z < d_1,\\[4pt]
\{\varepsilon_2,\mu_2,\kappa_2\}, & d_1 < z < \Lambda,
\end{cases}
\end{equation}
with periodic continuation,
\begin{equation}
\varepsilon(z+\Lambda)=\varepsilon(z), ~~
\mu(z+\Lambda)=\mu(z),~~
\kappa(z+\Lambda)=\kappa(z).
\end{equation}

Each layer is assumed to be linear, lossless, isotropic, and chiral, with real-valued constitutive parameters. All material parameters are piecewise constant, with discontinuities only at the layer interfaces.

For normal incidence ($k_x = k_y = 0$), the circularly polarized field components decouple and satisfy independent scalar Hill equations with the same effective potential. Inside each homogeneous layer, the effective Hill potential \eqref{eq:potential} reduces to
\begin{equation}
Q(z)=k^2\varepsilon_j\mu_j,
\qquad j=1,2,
\end{equation}
since $\varepsilon$ and $\mu$ are constant inside each layer and the chirality-dependent terms are eliminated by the Liouville transformation.

The envelope functions $\psi_\pm(z)$ therefore satisfy Helmholtz-type equations,
\begin{equation}
\frac{\mathrm{d}^2\psi_\pm}{\mathrm{d}z^2}
+q_j^2\psi_\pm=0,
\qquad
q_j=k\sqrt{\varepsilon_j\mu_j},
\label{eq:Helmholtz}
\end{equation}
where $q_j$ is the longitudinal wave number of the transformed field in layer $j$. The same wave number applies to both circular components, whereas the physical electric fields acquire opposite chirality-dependent phase shifts.

To construct the dispersion relation, we introduce the state vector
\begin{equation}
\boldsymbol{\Psi}_\pm(z)=
\begin{pmatrix}
E_\pm(z)\\[6pt]
\dfrac{1}{\mu(z)}
\left[
\dfrac{\mathrm{d}E_\pm}{\mathrm{d}z}
\mp ik\kappa(z)E_\pm(z)
\right]
\end{pmatrix}.
\label{eq:state_vector_layers}
\end{equation}
Both components of this state vector are continuous across an interface, as follows from the continuity of the tangential electric and magnetic fields.

Within layer $j$, the evolution equation takes the first-order form
\begin{equation}
\frac{\mathrm{d}}{\mathrm{d}z}
\boldsymbol{\Psi}_\pm
=
\begin{pmatrix}
\pm ik\kappa_j & \mu_j\\[6pt]
-q_j^2/\mu_j & \pm ik\kappa_j
\end{pmatrix}
\boldsymbol{\Psi}_\pm.
\label{eq:layer_evolution}
\end{equation}
Its solution over the thickness $d_j$ can be written as
\begin{equation}
\boldsymbol{\Psi}_\pm(z+d_j)
=
\mathcal{M}_{\pm j}
\boldsymbol{\Psi}_\pm(z),
\end{equation}
where the layer transfer matrix follows from the matrix-exponential solution of the constant-coefficient system (see Appendix~\ref{app:coeff}),
\begin{equation}
\mathcal{M}_{\pm j}
=
e^{\pm ik\kappa_jd_j}
\begin{pmatrix}
\cos(q_jd_j) &
\dfrac{\mu_j}{q_j}\sin(q_jd_j)\\[6pt]
-\dfrac{q_j}{\mu_j}\sin(q_jd_j) &
\cos(q_jd_j)
\end{pmatrix}.
\label{eq:layer_matrix}
\end{equation}
The exponential factor represents the chirality-dependent phase accumulation, while the matrix elements describe the propagation associated with the dielectric and magnetic properties of the layer.

At the interface $z=d_1$, continuity of the tangential electric and magnetic fields implies the following matching conditions (see Appendix~\ref{app:interface}):
\begin{equation}
\begin{aligned}
E_\pm(d_1^-)&=E_\pm(d_1^+),\\[6pt]
\left.
\frac{1}{\mu_2}
\left(
\frac{\mathrm{d}E_\pm}{\mathrm{d}z}
\mp ik\kappa_2 E_\pm
\right)
\right|_{d_1^+}
&=
\left.
\frac{1}{\mu_1}
\left(
\frac{\mathrm{d}E_\pm}{\mathrm{d}z}
\mp ik\kappa_1 E_\pm
\right)
\right|_{d_1^-}.
\end{aligned}
\label{eq:interface}
\end{equation}
Thus, the ordinary derivative of the electric field may be discontinuous at an interface, while the electromagnetic state vector \eqref{eq:state_vector_layers} remains continuous. In particular, for $\mu_1=\mu_2$, the derivative jump is
\begin{equation}
E_\pm'(d_1^+)-E_\pm'(d_1^-)
=
\pm ik(\kappa_2-\kappa_1)E_\pm(d_1).
\label{eq:interface_jump}
\end{equation}
This jump follows from the electromagnetic boundary conditions and does not represent an independent scattering potential associated with the chirality discontinuity.

The transfer matrix over one period of the structure is therefore
\begin{equation}
\mathcal{M}_\pm(\Lambda)
=
\mathcal{M}_{\pm2}\mathcal{M}_{\pm1}.
\end{equation}
Introducing the average chirality
\begin{equation}
\overline{\kappa}
=
\frac{\kappa_1d_1+\kappa_2d_2}{\Lambda},
\label{eq:mean_chirality_layers}
\end{equation}
the period transfer matrix can be factorized as
\begin{equation}
\mathcal{M}_\pm(\Lambda)
=
e^{\pm ik\overline{\kappa}\Lambda}
\mathcal{M}_0(\Lambda),
\label{eq:period_matrix_factorization}
\end{equation}
where $\mathcal{M}_0(\Lambda)$ is the chirality-independent transfer matrix obtained by multiplying the two matrices in Eq.~\eqref{eq:layer_matrix} without their exponential factors.

By Bloch's theorem, the state vector satisfies
\begin{equation}
\boldsymbol{\Psi}_\pm(z+\Lambda)
=
e^{iK_\pm\Lambda}
\boldsymbol{\Psi}_\pm(z),
\end{equation}
where $K_\pm$ denotes the Bloch wave number for each circular component. Since $\det\mathcal{M}_0=1$, the dispersion relation follows from
\begin{equation}
\cos[(K_\pm\mp k\overline{\kappa})\Lambda]
=
\frac{1}{2}\mathrm{tr}\mathcal{M}_0(\Lambda).
\label{eq:bloch_trace_layers}
\end{equation}

Evaluating the trace of the period transfer matrix yields the exact dispersion relation

\begin{equation}
\begin{split}
\cos[(K_\pm&\mp k\overline{\kappa})\Lambda]
=
\cos(q_1d_1)\cos(q_2d_2)\\
&-\frac{1}{2}
\left(
\frac{\mu_1q_2}{\mu_2q_1}
+\frac{\mu_2q_1}{\mu_1q_2}
\right)
\sin(q_1d_1)\sin(q_2d_2).
\end{split}
\label{eq:dispersion_2layer}
\end{equation}

Equation~\eqref{eq:dispersion_2layer} constitutes the exact dispersion relation for a two-layer periodic chiral medium at normal incidence. In general, the Bloch wave numbers for the two circular components are distinct, $K_+\neq K_-$, reflecting their opposite chirality-dependent phase accumulation. The right-hand side reproduces the familiar dispersion of a stratified achiral medium, while chirality enters through the additional phase shift $\pm k\overline{\kappa}\Lambda$. Consequently, the positions and widths of the photonic stop bands are determined by the dielectric and magnetic contrasts and remain independent of the chirality parameters. In the achiral limit $\kappa_1=\kappa_2=0$, the dispersion becomes identical for both circular components.

\begin{figure*}[t!]
\centering
\includegraphics[width=1.0\linewidth]{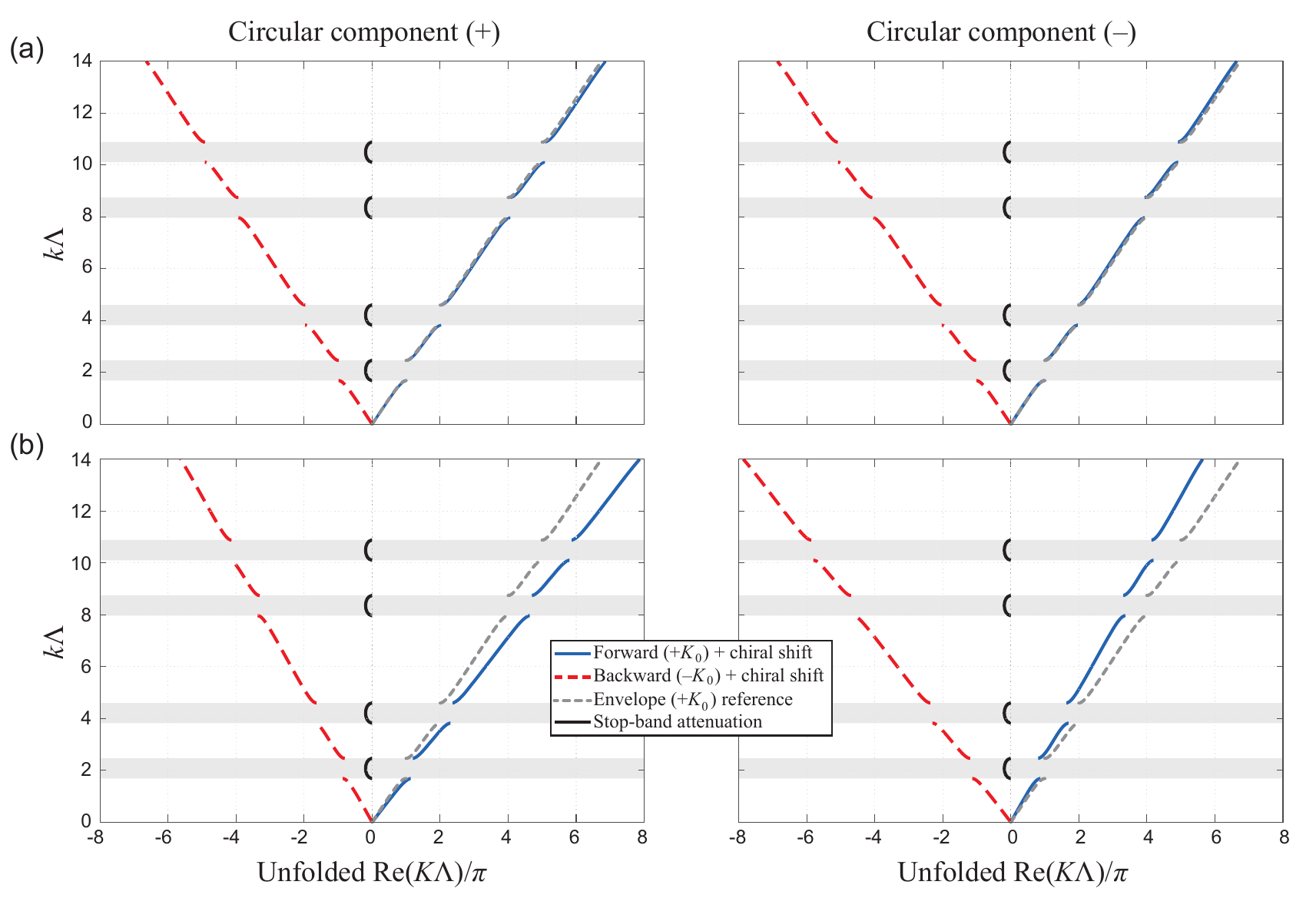}
\caption{Floquet--Bloch dispersion of a two-layer periodic isotropic chiral medium with dielectric contrast. Rows (a) and (b) correspond to $\kappa_1=0.05$ and $\kappa_1=0.50$, respectively, with $\kappa_2=0$. The left and right columns show the $(+)$ and $(-)$ circular field components in a fixed transverse basis. The remaining parameters are $\varepsilon_1=4$, $\varepsilon_2=1$, $\mu_1=\mu_2=1$, and $d_1=d_2=\Lambda/2$. Solid blue and dashed red curves represent the forward and backward Bloch branches in the unfolded wave-number representation, whereas dashed gray curves indicate the corresponding chirality-independent envelope dispersion. Shaded horizontal regions denote the common photonic stop bands, and black curves show the spatial attenuation determined by the imaginary part of the envelope Bloch wave number. Increasing the chirality parameter produces opposite shifts of the Bloch branches for the two circular components without changing the frequencies or widths of the stop bands.}
\label{fig:dispersion}
\end{figure*}

Figure~\ref{fig:dispersion} shows the Floquet--Bloch dispersion of a one-dimensional multilayer composed of alternating dielectric and chiral layers, representing the simplest two-layer periodic chiral structure. The dispersion is plotted as a function of the normalized free-space wave number $k\Lambda$, highlighting the real part of the Bloch wave number and the formation of photonic stop bands. Two regimes are considered: weak chirality ($\kappa_1=0.05$, upper row) and stronger chirality ($\kappa_1=0.50$, lower row). As chirality increases, the displacement of the Bloch branches becomes more pronounced and occurs in opposite directions for the two circular components. However, the photonic stop bands remain at the same frequencies and retain identical widths and attenuation constants. This behavior is consistent with the exact phase transformation derived above and with the established transfer-matrix description of layered chiral media \cite{Jaggard_IEEE_1989, Jaggard_JOSAA_1992, Tuz_JOSAA_2008}.


\subsection{Alternating Chirality and Polarization Conversion}

We now focus on the particularly instructive case of alternating chirality, $\kappa_1=-\kappa_2=\kappa$, corresponding to a periodic sign reversal of the (real) magnetoelectric coupling, for which the chirality jump at the interface between the first and second layers is $\kappa_2-\kappa_1=-2\kappa$. As follows from the electromagnetic boundary conditions \eqref{eq:interface}, this discontinuity produces a jump in the ordinary derivative of the electric field, while the corresponding covariant derivative remains continuous. For equal permeabilities, the derivative jump takes the form
\begin{equation}
E_\pm'(d_1^+)-E_\pm'(d_1^-)
=\mp 2ik\kappa E_\pm(d_1).
\end{equation}
Thus, the chirality discontinuity does not introduce an independent scattering potential, and no additional interface matrix is required when the continuous electromagnetic state vector is used.

This antisymmetric configuration is of particular interest because, for equal layer thicknesses $d_1=d_2$, it represents a zero-average chirality structure,
\begin{equation}
\langle\kappa\rangle=
\frac{1}{\Lambda}
(\kappa_1d_1+\kappa_2d_2)=0.
\end{equation}
According to Eq.~\eqref{eq:dispersion_2layer}, the helicity-dependent Bloch phase shift then vanishes, and the dispersion relations for the two circular components coincide. Therefore, alternating chirality with zero average does not induce helicity-dependent band splitting, although the electromagnetic fields retain opposite local phase variations within each unit cell.

Further simplification is obtained when the two layers are otherwise identical, i.e.,
\begin{equation}
\varepsilon_1=\varepsilon_2=\varepsilon,\qquad
\mu_1=\mu_2=\mu,\qquad
d_1=d_2=d.
\label{eq:conditions}
\end{equation}
In this symmetric limit, the dispersion relation reduces to the compact analytic form
\begin{equation}
\cos(2K_\pm d)
=\cos^2(qd)-\sin^2(qd)=\cos(2qd),
\label{eq:dispersion_pm}
\end{equation}
where $q=k\sqrt{\varepsilon\mu}$. Consequently, the Bloch spectrum coincides with that of a homogeneous dielectric medium and contains no photonic stop bands. The periodic reversal of chirality produces only a helicity-dependent phase modulation within each unit cell, which is compensated over the complete period.

Although the Bloch spectrum is independent of alternating chirality with zero average, polarization conversion may occur when the accumulated chiral phase over a finite structure is nonzero. To examine this effect, we consider a finite sequence of $N$ identical periods illuminated at normal incidence by a linearly polarized plane wave. The transmitted field can be decomposed into two circular components, whose transmission amplitudes are related by
\begin{equation}
t_\pm=t_0\exp(\pm i\Theta),
\end{equation}
where $t_0$ is the transmission amplitude of the corresponding achiral multilayer and
\begin{equation}
\Theta=kN\Lambda\langle\kappa\rangle
=kN(\kappa_1d_1+\kappa_2d_2)
\end{equation}
is the accumulated chiral phase.

Recombining the circular components into the linear polarization basis gives the co-polarized and cross-polarized power transmission coefficients,
\begin{equation}
\begin{split}
T_{\mathrm{co}}&=T_0\cos^2\Theta,\\[4pt]
T_{\mathrm{cross}}&=T_0\sin^2\Theta,
\end{split}
\label{eq:transmission_linear}
\end{equation}
where $T_0=|t_0|^2$ is the total power transmittance of the corresponding achiral structure for identical incident and exit media. Thus, chirality determines the redistribution of transmitted power between the two linear polarizations, whereas the total transmittance remains independent of the chirality parameters.

\begin{figure*}[t!]
\centering
\includegraphics[width=1.0\linewidth]{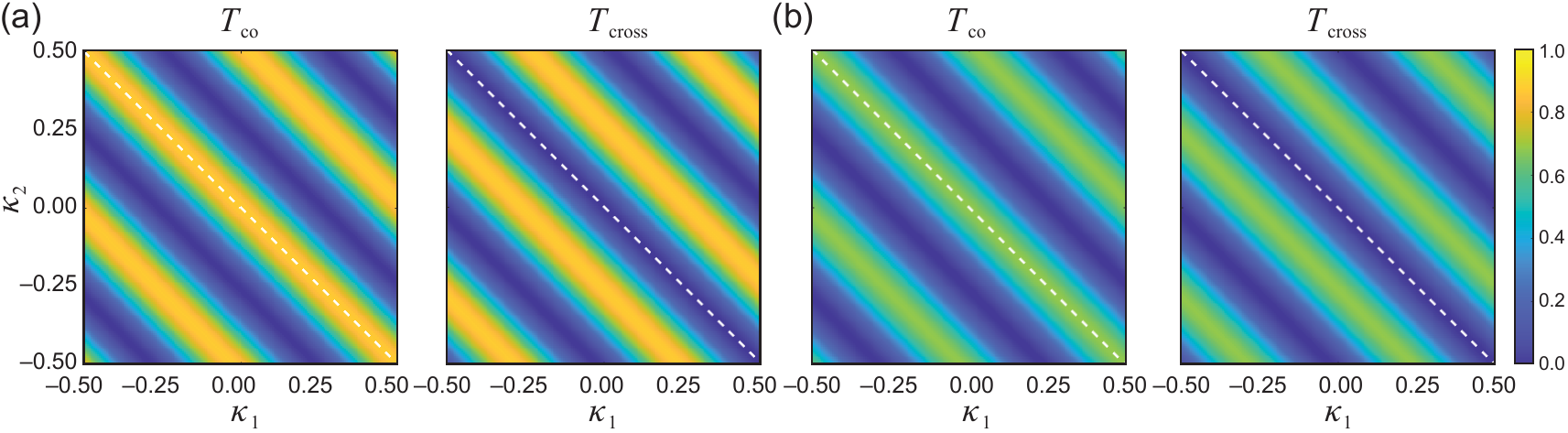}
\caption{Co-polarized ($T_{\mathrm{co}}$) and cross-polarized ($T_{\mathrm{cross}}$) power transmission coefficients of a finite two-layer chiral photonic crystal as functions of the chirality parameters $\kappa_1$ and $\kappa_2$. Panels (a) and (b) correspond to the dielectric configurations $(\varepsilon_1,\varepsilon_2)=(4,1)$ and $(4,4)$, respectively. The left and right maps in each panel show the co-polarized and cross-polarized transmission for a normally incident linearly polarized plane wave. The remaining parameters are $\mu_1=\mu_2=1$, $d_1=d_2=\Lambda/2$, $N=10$, and $k\Lambda=1.2$. The structure is surrounded by air on both sides. White dashed lines indicate $\kappa_1=-\kappa_2$, corresponding to zero average chirality and vanishing polarization conversion. The diagonal stripe patterns arise from the periodic dependence of the transmission coefficients on the accumulated chiral phase. Differences between the two dielectric configurations originate from their different total transmittances, including reflections at the internal and external interfaces. The common color scale represents absolute power transmission coefficients.}
\label{fig:pm_chirality}
\end{figure*}

Figure~\ref{fig:pm_chirality} shows the dependence of the co-polarized and cross-polarized transmission coefficients on the chirality parameters of two adjacent layers. Two dielectric configurations are considered: a structure with dielectric contrast, $(\varepsilon_1,\varepsilon_2)=(4,1)$, and a structure with identical dielectric layers, $(\varepsilon_1,\varepsilon_2)=(4,4)$. For equal layer thicknesses, the accumulated chiral phase is $\Theta=(kN\Lambda/2)(\kappa_1+\kappa_2)$. Consequently, the transmission coefficients are constant along lines of fixed $\kappa_1+\kappa_2$, producing the diagonal patterns observed in the maps. Along the line $\kappa_1=-\kappa_2$, the optical rotation accumulated in the first layer is compensated in the second, and the cross-polarized transmission vanishes. Additional lines of zero cross-polarized transmission occur whenever $\Theta=m\pi$, where $m$ is an integer. The lower maximum transmission in the $(4,4)$ configuration at the chosen frequency results from reflections at the external boundaries, since the impedance of the dielectric structure differs from that of the surrounding air. These results are consistent with earlier studies of polarization conversion in finite chiral multilayers \cite{Tuz_PIER_2010} and illustrate the separation between chirality-dependent polarization rotation and dielectric-contrast-induced reflection.


\subsection{Connection to Mathieu's Equation}

Equation~\eqref{eq:dispersion_2layer} provides an exact closed-form dispersion relation for the two-layer chiral structure. To establish its connection with the Mathieu equation, we consider a weak dielectric contrast between adjacent layers while retaining the periodic variation of chirality.

For simplicity, we assume a constant permeability $\mu_1=\mu_2=\mu$ and equal layer thicknesses $d_1=d_2=d$, so that $\Lambda=2d$. The permittivity profile can be represented by a Fourier series,
\begin{equation}
\varepsilon(z)=\overline{\varepsilon}
+\sum_{m=1}^{\infty}
\left[
a_m\cos(mGz)+b_m\sin(mGz)
\right],
\end{equation}
where $G=2\pi/\Lambda$ and
\begin{equation}
\overline{\varepsilon}=
\frac{\varepsilon_1+\varepsilon_2}{2}.
\end{equation}

For the two-layer configuration, the Fourier expansion contains only odd harmonics. Retaining the first harmonic and choosing the spatial origin appropriately, we obtain
\begin{equation}
\varepsilon(z)\approx
\overline{\varepsilon}
+\delta\varepsilon_{\mathrm{eff}}\cos(Gz),
\label{eq:layer_fourier}
\end{equation}
where
\begin{equation}
\delta\varepsilon_{\mathrm{eff}}
=\frac{2}{\pi}(\varepsilon_1-\varepsilon_2).
\label{eq:effective_modulation}
\end{equation}
The first-harmonic approximation describes the dominant spatial modulation of the dielectric profile and becomes useful for analyzing the vicinity of the first Bragg resonance in the weak-contrast regime.

According to the Liouville transformation~\eqref{eq:Liouville_full}, the helicity-resolved envelope functions satisfy identical Hill equations. Substituting Eq.~\eqref{eq:layer_fourier} gives
\begin{equation}
\frac{\mathrm{d}^2\psi_\pm}{\mathrm{d}z^2}
+k^2\mu
\left[
\overline{\varepsilon}
+\delta\varepsilon_{\mathrm{eff}}\cos(Gz)
\right]\psi_\pm=0.
\label{eq:layer_mathieu_approx}
\end{equation}

Introducing the dimensionless coordinate $\xi=Gz/2$, Eq.~\eqref{eq:layer_mathieu_approx} reduces to the canonical Mathieu equation~\eqref{eq:Mathieu}, with the effective parameters
\begin{equation}
a=\frac{4k^2\mu\overline{\varepsilon}}{G^2},
\qquad
q=-\frac{2k^2\mu\delta\varepsilon_{\mathrm{eff}}}{G^2}.
\label{eq:layer_mathieu_parameters}
\end{equation}

The parameters $a$ and $q$ are independent of the chirality parameters $\kappa_1$ and $\kappa_2$. Therefore, the approximate Mathieu spectrum describes the same underlying band structure for both circularly polarized components, consistent with the exact two-layer dispersion relation~\eqref{eq:dispersion_2layer}.

The first Bragg resonance occurs near
\begin{equation}
k_{\mathrm B}\approx
\frac{G}{2\sqrt{\mu\overline{\varepsilon}}}
=
\frac{\pi}{2d\sqrt{\mu\overline{\varepsilon}}}.
\label{eq:layer_bragg}
\end{equation}
In the weak-contrast limit, the opening of the first stop band is governed by the effective modulation parameter $q$, whereas the chirality parameters do not contribute to its width.

Although the envelope equations are independent of chirality, the physical Bloch wave numbers retain the helicity-dependent shifts
\begin{equation}
K_\pm=K_0\pm k\overline{\kappa},
\qquad
\overline{\kappa}=
\frac{\kappa_1d_1+\kappa_2d_2}{\Lambda}.
\label{eq:layer_mathieu_shift}
\end{equation}
For the antisymmetric configuration $\kappa_1=-\kappa_2$ with equal layer thicknesses, $\overline{\kappa}=0$, and the two circular components have identical Bloch spectra. In particular, when $\varepsilon_1=\varepsilon_2$, the effective modulation parameter vanishes, $q=0$, and the Mathieu equation reduces to the homogeneous wave equation, consistently with Eq.~\eqref{eq:dispersion_pm}.

Thus, in the weak-dielectric-contrast regime, the exact dispersion relation of the two-layer chiral photonic crystal can be approximated by the Mathieu spectrum obtained from the leading spatial harmonic of the dielectric modulation. This correspondence establishes a connection between discontinuously and continuously modulated chiral media. The dielectric contrast determines the formation of photonic stop bands, while chirality contributes a helicity-dependent Bloch phase without changing their spectral boundaries at normal incidence.


\section{Kronig--Penney Reduction}
\label{sec:chiral_KP}

In this section, we develop a gauge-covariant electromagnetic extension of the Kronig--Penney model for one-dimensional isotropic chiral media. Starting from the helicity-resolved wave equations, we derive an exact dispersion relation that separates the effects of periodic dielectric scattering and chirality-dependent phase accumulation. We then demonstrate that the resulting model emerges as a singular thin-layer limit of the exact two-layer transfer-matrix formulation, establishing a direct connection between finite-thickness chiral photonic crystals and periodic delta-function structures.

\subsection{Gauge-Covariant Electromagnetic Kronig--Penney Model}
\label{sec:KP_gauge_covariant}

For normal incidence and spatially uniform permeability $\mu$, the circularly polarized electric-field components $E_\pm(z)$ satisfy the wave equation
\begin{equation}
\left[
\mathcal{D}_\pm^2+k^2\mu\varepsilon(z)
\right]E_\pm(z)=0,
\label{eq:Q_dist}
\end{equation}
where
\begin{equation}
\mathcal{D}_\pm=
\frac{\mathrm{d}}{\mathrm{d}z}\mp ik\kappa(z)
\label{eq:KP_covariant_derivative}
\end{equation}
is a helicity-dependent covariant derivative. Equation~\eqref{eq:Q_dist} follows directly from Maxwell's equations and represents the starting point for constructing an electromagnetic generalization of the Kronig--Penney model. Unlike the conventional scalar wave equation, it explicitly incorporates spatially varying chirality through the differential operator.

We assume that the chirality parameter $\kappa(z)$ is piecewise constant and periodic with period $\Lambda$,
\begin{equation}
\kappa(z)=\kappa_j,\qquad z_j<z<z_{j+1},
\end{equation}
so that its derivative can be represented in the distributional sense as
\begin{equation}
\kappa'(z)=
\sum_j(\kappa_{j+1}-\kappa_j)
\delta(z-z_j).
\label{eq:kappa_prime}
\end{equation}
Expanding the covariant derivative in Eq.~\eqref{eq:Q_dist} gives
\begin{equation}
\begin{split}
E_\pm''\mp 2ik\kappa E_\pm'
+\bigl[
k^2(\varepsilon\mu-\kappa^2)
\mp ik\kappa'
\bigr]E_\pm=0.
\end{split}
\label{eq:KP_expanded}
\end{equation}
Although this equation contains singular terms proportional to $\kappa'(z)$, they cannot be considered independent delta-function scattering potentials. These terms originate from the covariant differential operator and must be treated together with the first-derivative contribution.

Equation~\eqref{eq:Q_dist} can be rewritten in a generalized Schr\"odinger form,
\begin{equation}
-\mathcal{D}_\pm^2 E_\pm(z)
+V(z,k)E_\pm(z)
=p^2E_\pm(z),
\label{eq:Schrodinger}
\end{equation}
where
\begin{equation}
\begin{split}
p^2&=k^2\mu\varepsilon_b,\\
V(z,k)&=k^2\mu[\varepsilon_b-\varepsilon(z)].
\end{split}
\label{eq:formal_potential}
\end{equation}
Here $\varepsilon_b$ denotes the background permittivity. The periodic dielectric modulation acts as an effective scalar potential, whereas chirality enters through the helicity-dependent covariant derivative. In contrast to the electronic Kronig--Penney model \cite{Kronig_rspa_1931}, the effective electromagnetic potential depends explicitly on the frequency.

To determine the interface conditions, we first consider a discontinuity of chirality at $z=z_j$, without a singular dielectric sheet. Continuity of the tangential electric and magnetic fields requires
\begin{equation}
E_\pm(z_j^-)=E_\pm(z_j^+),
\label{eq:KP_field_continuity}
\end{equation}
and
\begin{equation}
\begin{split}
\left.
\frac{1}{\mu}
\left(
\frac{\mathrm{d}E_\pm}{\mathrm{d}z}
\mp ik\kappa_{j+1}E_\pm
\right)
\right|_{z_j^+}
={}&
\left.
\frac{1}{\mu}
\left(
\frac{\mathrm{d}E_\pm}{\mathrm{d}z}
\mp ik\kappa_j E_\pm
\right)
\right|_{z_j^-}.
\end{split}
\label{eq:KP_boundary_conditions}
\end{equation}
For uniform permeability, these conditions give
\begin{equation}
E_\pm'(z_j^+)-E_\pm'(z_j^-)
=\pm ik(\kappa_{j+1}-\kappa_j) E_\pm(z_j).
\label{eq:jump_condition}
\end{equation}
This result is identical to Eq.~\eqref{eq:interface_jump} and confirms that a discontinuity of chirality modifies the ordinary derivative of the physical electric field without introducing an independent scattering potential at normal incidence.

To establish the connection with the conventional Kronig--Penney equation, we employ the generalized Liouville transformation \eqref{eq:Liouville_full}. Since $\mu$ is constant, the prefactor $\sqrt{\mu}$ does not affect the differential equation. Applying this transformation to Eq.~\eqref{eq:Schrodinger} yields
\begin{equation}
-\frac{\mathrm{d}^2\psi_\pm}{\mathrm{d}z^2}
+V(z,k)\psi_\pm(z)
=p^2\psi_\pm(z).
\label{eq:KP_envelope_Schrodinger}
\end{equation}
Thus, the same envelope functions $\psi_\pm$ introduced in Sec.~\ref{sec:reduction} satisfy a scalar Schr\"odinger-type equation. The chirality-dependent terms are eliminated exactly, whereas the periodic dielectric modulation remains in the effective potential $V(z,k)$. At an ordinary interface without a singular dielectric sheet, both $\psi_\pm$ and their first derivatives are continuous for uniform permeability.

We now consider the Kronig--Penney limit, in which periodically repeated dielectric layers become infinitesimally thin while their integrated permittivity contrast remains finite. The corresponding profile is
\begin{equation}
\varepsilon(z)=\varepsilon_b+
\sigma\sum_{m=-\infty}^{\infty}
\delta(z-m\Lambda),
\label{eq:KP_dielectric_profile}
\end{equation}
where $\sigma$ is the integrated dielectric contrast of an individual layer and has the dimension of length. The effective periodic potential then becomes
\begin{equation}
V(z,k)=-k^2\mu\sigma
\sum_{m=-\infty}^{\infty}
\delta(z-m\Lambda).
\label{eq:KP_potential}
\end{equation}

Combining Eqs.~\eqref{eq:Q_dist} and \eqref{eq:KP_dielectric_profile}, we obtain the chiral electromagnetic Kronig--Penney equation,
\begin{equation}
\begin{split}
\biggl[
\left(
\frac{\mathrm{d}}{\mathrm{d}z}
\mp ik\kappa(z)
\right)^2+p^2
&+k^2\mu\sigma\\
&\times\sum_m\delta(z-m\Lambda)
\biggr]E_\pm=0.
\end{split}
\label{eq:chiral_KP_equation}
\end{equation}
This formulation combines a periodic scalar delta-function potential with a helicity-dependent covariant derivative. The two contributions have distinct roles in the spectral properties of the structure.

To derive the matching conditions at a dielectric sheet, consider the interface $z=m\Lambda$, where a discontinuity of chirality may also be present. Integration of Eq.~\eqref{eq:chiral_KP_equation} across the sheet gives continuity of the physical electric field,
\begin{equation}
\begin{split}
E_\pm(m\Lambda^-)
=E_\pm(m\Lambda^+),
\end{split}
\label{eq:KP_delta_continuity}
\end{equation}
and the derivative jump condition
\begin{equation}
\begin{split}
E_\pm'(m\Lambda^+)-E_\pm'(m\Lambda^-)&=\pm ik(\kappa^+-\kappa^-)E_\pm(m\Lambda)\\
&\quad-k^2\mu\sigma E_\pm(m\Lambda),
\end{split}
\label{eq:KP_delta_jump_E}
\end{equation}
where $\kappa^\pm=\kappa(m\Lambda^\pm)$ are the limiting values of the chirality parameter on the two sides of the sheet. The first contribution is associated with the discontinuity of chirality and reproduces Eq.~\eqref{eq:jump_condition} in the absence of a dielectric sheet. The second contribution originates from the singular dielectric response and represents a genuine scattering mechanism.

Applying the Liouville transformation, the corresponding matching conditions for the envelope functions become
\begin{equation}
\psi_\pm(m\Lambda^-)
=\psi_\pm(m\Lambda^+),
\end{equation}
and
\begin{equation}
\begin{split}
\psi_\pm'(m\Lambda^+)-\psi_\pm'(m\Lambda^-)
=-k^2\mu\sigma\psi_\pm(m\Lambda).
\end{split}
\label{eq:KP_delta_jump}
\end{equation}
Thus, the chirality-dependent contribution is eliminated from the matching conditions for the transformed field, while the dielectric delta-function contribution remains. The corresponding interface matrix, acting on the state vector $(\psi_\pm,\psi_\pm')^T$, is
\begin{equation}
\mathcal{J}=
\begin{pmatrix}
1&0\\[4pt]
-k^2\mu\sigma&1
\end{pmatrix}.
\label{eq:KP_interface_matrix}
\end{equation}
Unlike discontinuities of chirality, dielectric delta-function sheets introduce genuine electromagnetic scattering and are responsible for the formation of photonic stop bands.

Between adjacent sheets, the transformed fields propagate through the homogeneous background with wave number $p=k\sqrt{\varepsilon_b\mu}$. The propagation matrix over one period is
\begin{equation}
\mathcal{P}(\Lambda)=
\begin{pmatrix}
\cos(p\Lambda)&
\dfrac{\sin(p\Lambda)}{p}\\[6pt]
-p\sin(p\Lambda)&
\cos(p\Lambda)
\end{pmatrix}.
\label{eq:KP_propagation_matrix}
\end{equation}
Choosing the unit-cell boundaries immediately after successive dielectric sheets, the unit-cell transfer matrix for the transformed fields is
\begin{equation}
\mathcal{M}_0(\Lambda)=
\mathcal{J}\mathcal{P}(\Lambda),
\qquad
\det\mathcal{M}_0=1.
\label{eq:KP_cell_matrix}
\end{equation}
Applying the Bloch condition to the transformed fields yields
\begin{equation}
\cos(K_0\Lambda)
=\frac{1}{2}\operatorname{tr}\mathcal{M}_0(\Lambda)
=\cos(p\Lambda)
-\frac{k^2\mu\sigma}{2p}\sin(p\Lambda).
\label{eq:KP_envelope_dispersion}
\end{equation}

The physical electric fields acquire an additional helicity-dependent phase over one period,
\begin{equation}
\Phi_\pm=\pm k\overline{\kappa}\Lambda,
\end{equation}
where
\begin{equation}
\overline{\kappa}=
\frac{1}{\Lambda}
\int_0^\Lambda\kappa(z)\,\mathrm{d}z.
\end{equation}
Consequently, the physical Bloch wave numbers are related to the Bloch wave number of the envelope functions by
\begin{equation}
K_\pm=K_0\pm k\overline{\kappa}
\quad(\mathrm{mod}\;2\pi/\Lambda).
\label{eq:KP_Bloch_shift}
\end{equation}
The resulting dispersion relation of the chiral Kronig--Penney model is
\begin{equation}
\cos\left[
(K_\pm\mp k\overline{\kappa})\Lambda
\right]
=\cos(p\Lambda)-\frac{k^2\mu\sigma}{2p}\sin(p\Lambda).
\label{eq:KP_dispersion}
\end{equation}

Equation~\eqref{eq:KP_dispersion} represents the central result of the chiral Kronig--Penney reduction. The dielectric delta-function potential determines the spectral pass and stop bands, whereas chirality produces opposite shifts of the physical Bloch wave numbers. For real-valued material parameters and $p>0$, the stop-band condition is
\begin{equation}
\left|
\cos(p\Lambda)
-\frac{k^2\mu\sigma}{2p}\sin(p\Lambda)
\right|>1.
\label{eq:KP_gap_condition}
\end{equation}
Thus, the frequency intervals of forbidden Bloch propagation are independent of the chirality profile, consistently with the exact two-layer dispersion relation~\eqref{eq:dispersion_2layer}.

For alternating chirality with $\kappa_1=-\kappa_2$ and equal layer thicknesses, the average chirality vanishes, $\overline{\kappa}=0$. In this case, the physical Bloch dispersion coincides with that of the underlying scalar Kronig--Penney problem, although the electric fields retain helicity-dependent phase variations within each unit cell.

The resulting formulation provides a gauge-covariant electromagnetic extension of the Kronig--Penney model in which spatially varying chirality acts as an effective helicity-dependent gauge field. The periodic dielectric potential governs band formation, while the chiral contribution modifies the Bloch phase without changing the stop-band frequencies. 

\subsection{Singular Thin-Layer Limit of the Exact Two-Layer Dispersion}
\label{sec:KP_thin_layer}

We now demonstrate that the gauge-covariant Kronig--Penney model developed in the preceding subsection emerges as a singular limit of the exact two-layer chiral photonic crystal. This establishes a direct analytical connection between the transfer-matrix description of finite-thickness layers and the periodic delta-function potential introduced in Eq.~\eqref{eq:KP_dielectric_profile}.

Consider the two-layer unit cell defined in Sec.~\ref{sec:exact_bloch_layers}. We assume equal permeabilities, $\mu_1=\mu_2=\mu$, and let the thickness of the first layer approach zero, while the second layer represents the homogeneous background:
\begin{equation}
d_1=a,\qquad d_2=\Lambda-a,
\end{equation}
with $\varepsilon_2=\varepsilon_b$. To obtain a finite scattering contribution as $a\to0$, the permittivity of the first layer is scaled according to
\begin{equation}
\varepsilon_1(a)=\varepsilon_b+\frac{\sigma}{a},
\label{eq:KP_thin_permittivity}
\end{equation}
where $\sigma$ is the integrated dielectric contrast introduced in Eq.~\eqref{eq:KP_dielectric_profile}. Accordingly,
\begin{equation}
\lim_{a\to0}
a[\varepsilon_1(a)-\varepsilon_b]=\sigma.
\label{eq:KP_thin_limit}
\end{equation}
Thus, the dielectric contrast increases as the layer thickness decreases, while its integrated strength remains finite.

The longitudinal wave numbers in the two layers are
\begin{equation}
q_a=k\sqrt{\mu\varepsilon_1(a)},
\qquad
p=k\sqrt{\mu\varepsilon_b},
\end{equation}
and satisfy
\begin{equation}
q_a^2=p^2+\frac{k^2\mu\sigma}{a}.
\label{eq:KP_thin_wave_number}
\end{equation}
Introducing the notation $g=k^2\mu\sigma$, we obtain $q_a^2=p^2+g/a$. At fixed frequency and nonzero $\sigma$, the magnitude of $q_a$ scales as $a^{-1/2}$, whereas $q_a a$ tends to zero.

Substitution of these parameters into the exact two-layer dispersion relation~\eqref{eq:dispersion_2layer} gives
\begin{equation}
\begin{split}
\cos[(K_\pm&\mp k\overline{\kappa}_a)\Lambda]
=\cos(q_a a)\cos[p(\Lambda-a)]\\
&-\frac{1}{2}
\left(\frac{q_a}{p}+\frac{p}{q_a}\right)\sin(q_a a)\sin[p(\Lambda-a)],
\end{split}
\label{eq:KP_thin_exact}
\end{equation}
where the average chirality of the finite-thickness unit cell is
\begin{equation}
\overline{\kappa}_a=
\frac{\kappa_1a+\kappa_2(\Lambda-a)}{\Lambda}.
\label{eq:KP_thin_mean_chirality}
\end{equation}

To evaluate the limit, we expand the trigonometric functions for $q_a a\to0$. Using Eq.~\eqref{eq:KP_thin_wave_number}, we obtain
\begin{equation}
\begin{split}
\cos(q_a a)&=1+O(a),\\
\frac{\sin(q_a a)}{q_a}&=a+O(a^2),\\
q_a\sin(q_a a)&=g+O(a).
\end{split}
\label{eq:KP_thin_asymptotics}
\end{equation}
At the same time,
\begin{equation}
\begin{split}
\cos[p(\Lambda-a)]&=\cos(p\Lambda)+O(a),\\
\sin[p(\Lambda-a)]&=\sin(p\Lambda)+O(a).
\end{split}
\end{equation}

Substituting these asymptotic expressions into Eq.~\eqref{eq:KP_thin_exact} and retaining the leading contributions gives
\begin{equation}
\cos[(K_\pm\mp k\overline{\kappa}_a)\Lambda]
=\cos(p\Lambda)-\frac{g}{2p}\sin(p\Lambda)+O(a).
\label{eq:KP_thin_expansion}
\end{equation}
Consequently, as $a\to0$, the exact two-layer dispersion relation approaches
\begin{equation}
\cos[(K_\pm\mp k\overline{\kappa})\Lambda]
=\cos(p\Lambda)-\frac{k^2\mu\sigma}{2p}\sin(p\Lambda),
\label{eq:KP_thin_dispersion}
\end{equation}
where $\overline{\kappa}=\lim_{a\to0}\overline{\kappa}_a$, provided this limit exists. Equation~\eqref{eq:KP_thin_dispersion} coincides with the Kronig--Penney dispersion relation~\eqref{eq:KP_dispersion}, establishing the asymptotic correspondence between the two formulations.

The same result can be obtained directly at the level of the transfer matrix. In the basis of the phase-transformed field and its derivative, $(\psi_\pm,\psi_\pm')^T$, propagation through the thin dielectric layer is described by
\begin{equation}
\mathcal{P}_a=
\begin{pmatrix}
\cos(q_a a)&
\dfrac{\sin(q_a a)}{q_a}\\[6pt]
-q_a\sin(q_a a)&
\cos(q_a a)
\end{pmatrix}.
\label{eq:KP_thin_matrix}
\end{equation}
Using the asymptotic relations~\eqref{eq:KP_thin_asymptotics}, we find
\begin{equation}
\lim_{a\to0}\mathcal{P}_a=
\begin{pmatrix}
1&0\\[4pt]
-k^2\mu\sigma&1
\end{pmatrix}
=\mathcal{J}.
\label{eq:KP_matrix_limit}
\end{equation}
This limiting matrix is identical to the dielectric interface matrix~\eqref{eq:KP_interface_matrix} obtained independently from the derivative jump condition~\eqref{eq:KP_delta_jump}. The transfer matrix of the remaining background layer approaches $\mathcal{P}(\Lambda)$. Since the unit cell starts with the thin layer and ends with the background layer, its matrix is $\mathcal{M}_{0,a}=\mathcal{P}(\Lambda-a)\mathcal{P}_a$, and therefore
\begin{equation}
\lim_{a\to0}\mathcal{M}_{0,a}
=\mathcal{P}(\Lambda)\mathcal{J}.
\label{eq:KP_cell_matrix_limit}
\end{equation}
The ordering corresponds to a unit cell beginning immediately before the thin layer. The matrix $\mathcal{J}\mathcal{P}(\Lambda)$ used in Eq.~\eqref{eq:KP_cell_matrix} corresponds to a unit cell beginning immediately after a dielectric sheet. Both matrices have the same trace and eigenvalues and therefore yield identical Bloch dispersion relations.

The convergence can also be examined through the trace of the unit-cell transfer matrix. For the finite-thickness structure and its Kronig--Penney limit, the corresponding dispersion functions are given by the right-hand sides of Eqs.~\eqref{eq:KP_thin_exact} and \eqref{eq:KP_thin_dispersion}, respectively. Their comparison provides a direct numerical test of the singular thin-layer reduction.

\begin{figure}[t!]
\centering
\includegraphics[width=1.0\linewidth]{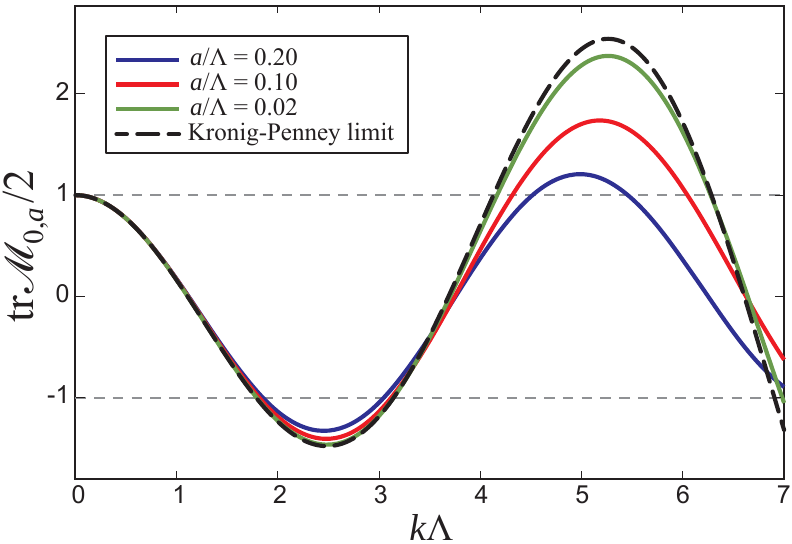}
\caption{Convergence of the exact two-layer Bloch dispersion function to the electromagnetic Kronig--Penney limit. Solid curves represent one-half of the trace of the chirality-independent unit-cell transfer matrix, $\operatorname{tr}\mathcal{M}_{0,a}/2$, for normalized dielectric-layer thicknesses $a/\Lambda=0.20$, $0.10$, and $0.02$. The black dashed curve corresponds to the singular Kronig--Penney limit. The integrated dielectric contrast is fixed at $\sigma/\Lambda=0.9$, with $\varepsilon_b=\mu=1$. Horizontal dashed lines indicate the band-edge conditions $\operatorname{tr}\mathcal{M}_0/2=\pm1$. As the dielectric-layer thickness decreases, the exact dispersion approaches the Kronig--Penney result, confirming the analytical thin-layer reduction.}
\label{fig:kronig_penney}
\end{figure}

Figure~\ref{fig:kronig_penney} illustrates the convergence of the exact two-layer dispersion function to the Kronig--Penney limit as the thickness of the dielectric layer decreases. The calculations are performed for a fixed integrated dielectric contrast, $\sigma/\Lambda=0.9$, with $\varepsilon_b=\mu=1$. For relatively thick dielectric layers ($a/\Lambda=0.20$), the exact dispersion exhibits noticeable deviations from the singular-limit result, particularly at higher normalized frequencies. These deviations progressively decrease as the layer thickness is reduced. At $a/\Lambda=0.02$, the exact dispersion closely follows the Kronig--Penney curve throughout the considered frequency range. The progressive convergence of the intersections with the band-edge levels, $\operatorname{tr}\mathcal{M}_0/2=\pm1$, demonstrates that the spectral boundaries of the finite-thickness structure approach those of the Kronig--Penney model as $a\to0$.

The chirality-dependent contribution can be considered independently. If $\kappa_1$ and $\kappa_2$ remain finite as $a\to0$, Eq.~\eqref{eq:KP_thin_mean_chirality} gives
\begin{equation}
\lim_{a\to0}\overline{\kappa}_a=\kappa_2.
\label{eq:KP_thin_chirality}
\end{equation}
Thus, in this particular limit, the shrinking layer contributes a vanishing chiral phase, and the remaining phase accumulation is determined by the background chirality. More generally, the dielectric thin-layer limit may be combined with an independently prescribed, bounded periodic chirality profile. In that case, the scalar Kronig--Penney dispersion remains unchanged, while the physical Bloch wave numbers acquire the shift $\pm k\overline{\kappa}$ determined by the spatially averaged chirality.

The asymptotic expansion is valid at fixed frequency as $a\to0$ and is not necessarily uniform over arbitrarily large frequency intervals. Consequently, deviations between the finite-thickness and singular-limit dispersion relations may become more pronounced at higher frequencies for a given nonzero layer thickness.

The singular thin-layer limit thus establishes the equivalence between the gauge-covariant electromagnetic Kronig--Penney model and the asymptotic transfer-matrix description of a periodically stratified chiral medium. The convergence is demonstrated both analytically, through the limiting transfer matrices and dispersion relations, and numerically, through the evolution of the Bloch dispersion function and its band edges. The dielectric contrast generates the effective delta-function scattering potential, whereas spatially varying chirality contributes a helicity-dependent gauge phase without modifying the underlying stop-band frequencies. Together with the Hill and Mathieu formulations developed above, this result provides a unified analytical description of periodic wave propagation in isotropic chiral media.


\section{Conclusions}

In this work, we have developed a comprehensive analytical framework for wave propagation in one-dimensional chiral photonic crystals, highlighting circular polarization as a fundamental organizing principle. By formulating Maxwell's equations in the circular polarization basis, we showed that under normal incidence the electromagnetic problem decouples into independent circularly polarized sectors, enabling an exact reduction to scalar Hill equations with periodic coefficients and a common, chirality-independent effective potential.

This helicity-resolved formulation provides a unified perspective that connects several complementary descriptions of chiral periodic media. In the weak-modulation regime, the system reduces to a Mathieu equation whose characteristic parameters are independent of chirality, allowing the photonic stop bands to be analyzed in terms of dielectric and magnetic modulation. For piecewise-constant structures, we derived an exact dispersion relation for a two-layer chiral stack and established a connection with a gauge-covariant electromagnetic extension of the Kronig--Penney model. Together, these results place transfer-matrix, Hill/Mathieu, and Kronig--Penney approaches within a single consistent framework.

A central result is that the spatially varying chirality contributes a helicity-dependent phase to the physical Bloch wave numbers without modifying the underlying photonic stop bands at normal incidence. In particular, alternating chirality with vanishing spatial average does not produce helicity-dependent band splitting, despite the presence of discontinuities at the interfaces between adjacent layers. The frequency positions and widths of the stop bands are instead determined by the dielectric and magnetic contrasts, while the mean chirality produces opposite shifts of the Bloch wave numbers for the two circularly polarized components.

Beyond reproducing known results, the present framework clarifies the role of chirality gradients and their relationship to electromagnetic interface conditions. We have shown that chirality discontinuities do not act as independent scattering potentials, whereas dielectric modulation gives rise to genuine periodic scattering and photonic band formation. The corresponding gauge transformation yields a common scalar spectral problem for both circular components, making the symmetry properties explicit and enabling the direct application of Floquet theory and the broader theory of periodic differential equations.

The analytical connections established here provide a transparent physical interpretation of chirality-dependent Bloch phases and polarization conversion in stratified media. They also offer a systematic basis for analyzing and designing polarization-sensitive photonic structures, including multilayer polarization rotators and filters. More broadly, the framework can be extended to more general propagation conditions, including oblique incidence, where coupling between circularly polarized components may introduce additional spectral and polarization effects.

\appendix


\section{Matrix Hill Equation for Oblique Propagation}
\label{app:oblique}
\renewcommand{\theequation}{A\arabic{equation}}
\setcounter{equation}{0}

For oblique propagation ($k_x \neq 0$, $k_y \neq 0$), the helicity components are no longer decoupled, as evidenced by the off-diagonal blocks of the transfer matrix ($\mathcal{M}_{\mathrm{CP}}$) in Eq.~\eqref{eq:mcp}. Consequently, right- and left-handed circularly polarized states are coupled, and helicity ceases to be a conserved quantity. The first-order system \eqref{eq:ODE_CP} can nevertheless be reduced to a second-order differential equation of the Hill type, although in the general case this equation is matrix-valued rather than scalar.

We partition the state vector as
\begin{equation}
\boldsymbol{\Phi} =
\begin{pmatrix}
\mathbf{E} \\[4pt] \mathbf{H}
\end{pmatrix},
\quad
\mathbf{E} = \begin{pmatrix} E_+ \\[4pt] E_- \end{pmatrix},
\quad
\mathbf{H} = \begin{pmatrix} H_+ \\[4pt] H_- \end{pmatrix},
\end{equation}
and rewrite Eq.~\eqref{eq:ODE_CP} in block form,
\begin{align}
\mathbf{E}^\prime &= ik\left(\mathcal{A}\mathbf{E} + \mathcal{B}\mathbf{H}\right), \label{eq:block1}\\[4pt]
\mathbf{H}^\prime &= ik\left(\mathcal{C}\mathbf{E} + \mathcal{D}\mathbf{H}\right), \label{eq:block2}
\end{align}
where the $2\times2$ matrices $\mathcal{A}$, $\mathcal{B}$, $\mathcal{C}$, and $\mathcal{D}$ are read directly from the matrix $\mathcal{M}_{\mathrm{CP}}$.

Solving Eq.~\eqref{eq:block1} for $\mathbf{H}$,
\begin{equation}
\mathbf{H}=
\mathcal{B}^{-1}
\left(\frac{1}{ik}\mathbf{E}^\prime - \mathcal{A}\mathbf{E}\right),
\end{equation}
and substituting this expression into Eq.~\eqref{eq:block2}, we obtain a second-order differential equation for $\mathbf{E}$,
\begin{equation}
\mathbf{E}^{\prime\prime} + \mathcal{P}(z)\mathbf{E}^\prime + \mathcal{R}(z)\mathbf{E} = 0,
\label{eq:matrix_second}
\end{equation}
where $\mathcal{P}(z)$ and $\mathcal{R}(z)$ are $2\times2$ matrix-valued periodic functions determined by the material parameters $\varepsilon(z)$, $\mu(z)$, $\kappa(z)$, and the transverse wavevector components. This reduction assumes that the matrix $\mathcal{B}(z)$ is invertible throughout the region considered. A mathematically general formulation of such systems and the method of their solution can be found in Ref.~\cite{Jakubovich_1975}.

The first-derivative term can be eliminated by a generalized matrix Liouville transformation,
\begin{equation}
\mathbf{E}(z)=
\mathcal{S}(z)\boldsymbol{\psi}(z),
\end{equation}
where the transformation matrix $\mathcal{S}(z)$ satisfies
\begin{equation}
2\mathcal{S}^\prime + \mathcal{P}\mathcal{S} = 0.
\end{equation}
This transformation yields the canonical matrix second-order wave equation
\begin{equation}
\boldsymbol{\psi}^{\prime\prime} + \mathcal{V}(z)\boldsymbol{\psi} = 0,
\label{eq:matrix_Hill}
\end{equation}
with the effective matrix potential
\begin{equation}
\mathcal{V}(z)=
\mathcal{S}^{-1}\left(\mathcal{R} - \frac{1}{2}\mathcal{P}^\prime - \frac{1}{4}\mathcal{P}^2\right)\mathcal{S}.
\end{equation}

Although the original coefficient matrices $\mathcal{P}(z)$ and $\mathcal{R}(z)$ are periodic, the transformation matrix $\mathcal{S}(z)$ need not be periodic. Consequently, the transformed matrix potential $\mathcal{V}(z)$ is not necessarily periodic. The Floquet spectrum can nevertheless be determined from the monodromy matrix of the original first-order Maxwell system.

Equation~\eqref{eq:matrix_Hill} is a coupled Hill system that describes the evolution of helicity-mixed envelope functions in a stratified chiral medium under oblique incidence. Unlike in the normal-incidence case, no scalar Hill equation exists in general: instead, the band structure must be determined from the Floquet spectrum of the matrix-valued differential system.

In the limit $k_x,k_y \to 0$, the matrix $\mathcal{V}(z)$ becomes diagonal, and Eq.~\eqref{eq:matrix_Hill} reduces to the independent scalar Hill equations for the helicity components $E_\pm$.


\section{Derivation of the Canonical Wave Equation and Invariant Potential}
\label{app:derivation_Q}
\renewcommand{\theequation}{B\arabic{equation}}
\setcounter{equation}{0}

The second-order differential equation governing normal-incidence
propagation through a one-dimensional inhomogeneous chiral medium can
be written as
\begin{equation}
E_\pm^{\prime\prime}
+\mathcal{P}_\pm(z)E_\pm^\prime
+\mathcal{R}_\pm(z)E_\pm=0,
\label{eq:app_compact_form}
\end{equation}
where
\begin{align}
\mathcal{P}_\pm(z)
&=\mp 2ik\kappa-\frac{\mu^\prime}{\mu},
\\
\mathcal{R}_\pm(z)
&=k^2(\varepsilon\mu-\kappa^2)
\mp ik\kappa^\prime
\pm ik\kappa\frac{\mu^\prime}{\mu},
\end{align}
and $\varepsilon$, $\mu$, and $\kappa$ are functions of $z$.

To eliminate the first-derivative term, we introduce
\begin{equation}
E_\pm(z)=A(z)B_\pm(z)\psi_\pm(z),
\label{eq:app_transformation}
\end{equation}
with
\begin{equation}
A(z)=\sqrt{\mu(z)},\qquad
B_\pm(z)=
\exp\left(
\pm ik\int_0^z\kappa(\zeta)\,\mathrm{d}\zeta
\right).
\end{equation}
Their derivatives are
\begin{equation}
A^\prime
=\frac{1}{2}\frac{\mu^\prime}{\mu}A,
\qquad
A^{\prime\prime}
=
\left[
\frac{1}{2}\frac{\mu^{\prime\prime}}{\mu}
-\frac{1}{4}
\left(\frac{\mu^\prime}{\mu}\right)^2
\right]A,
\end{equation}
and
\begin{equation}
B_\pm^\prime
=\pm ik\kappa B_\pm,
\qquad
B_\pm^{\prime\prime}
=
\left(
\pm ik\kappa^\prime-k^2\kappa^2
\right)B_\pm.
\end{equation}

Consequently,
\begin{equation}
E_\pm^\prime
=
AB_\pm
\left[
\psi_\pm^\prime+
\left(
\frac{1}{2}\frac{\mu^\prime}{\mu}
\pm ik\kappa
\right)\psi_\pm
\right],
\label{eq:app_E_prime}
\end{equation}
and
\begin{align}
E_\pm^{\prime\prime}
&=AB_\pm\Bigg\{
\psi_\pm^{\prime\prime}
+
\left(
\frac{\mu^\prime}{\mu}
\pm2ik\kappa
\right)\psi_\pm^\prime
\nonumber\\
&\quad+
\left[
\frac{1}{2}\frac{\mu^{\prime\prime}}{\mu}
-\frac{1}{4}
\left(\frac{\mu^\prime}{\mu}\right)^2
\pm ik\kappa^\prime
\pm ik\kappa\frac{\mu^\prime}{\mu}
-k^2\kappa^2
\right]\psi_\pm
\Bigg\}.
\label{eq:app_E_prime2}
\end{align}

Substitution of Eqs.~\eqref{eq:app_E_prime} and
\eqref{eq:app_E_prime2} into Eq.~\eqref{eq:app_compact_form},
followed by division by the common nonzero factor $AB_\pm$, shows
that the coefficient of $\psi_\pm^\prime$ vanishes. The terms
proportional to $\kappa^2$, $\kappa^\prime$, and
$\kappa\mu^\prime/\mu$ also cancel. The resulting equation therefore
takes the canonical form \eqref{eq:Hill_canonical_full}.

Thus, after extracting the helicity-dependent chiral phase through $B_\pm(z)$, both circularly polarized components obey the same canonical equation. The chirality parameter $\kappa(z)$ does not appear explicitly in the invariant potential $Q(z)$. Its contribution is contained in the helicity-dependent phase factor $B_\pm(z)$.


\section{Second-order ODE with constant coefficients}
\label{app:coeff}
\renewcommand{\theequation}{C\arabic{equation}}
\setcounter{equation}{0}

Consider a system of $N$ second-order linear differential equations with constant coefficients written in vector form \cite{Jakubovich_1975}
\begin{equation}
\frac{\mathrm{d}^2\boldsymbol{\psi}}{\mathrm{d}\xi^2}+\mathcal{Q}\,\boldsymbol{\psi}=0,
\label{eq:second_order_ODE}
\end{equation}
where $\mathcal{Q}$ is a constant $N\times N$ matrix. Introducing the extended state vector
\begin{equation}
\boldsymbol{\Psi}=
\begin{pmatrix}
\boldsymbol{\psi} \\[6pt]
\dfrac{\mathrm{d}\boldsymbol{\psi}}{\mathrm{d}\xi}
\end{pmatrix},
\end{equation}
Equation~\eqref{eq:second_order_ODE} can be rewritten as a first-order system
\begin{equation}
\frac{\mathrm{d}\boldsymbol{\Psi}}{\mathrm{d}\xi}=\mathcal{A}\,\boldsymbol{\Psi},
\end{equation}
with the $2N\times 2N$ matrix
\begin{equation}
\mathcal{A}=
\begin{pmatrix}
0 & \mathcal{I} \\[6pt]
-\mathcal{Q} & 0
\end{pmatrix},
\end{equation}
where $\mathcal{I}$ denotes the $N\times N$ identity matrix. The solution of Eq.~\eqref{eq:second_order_ODE} is uniquely determined by the initial conditions $\boldsymbol{\psi}(0)$ and $\boldsymbol{\psi}^\prime(0)$ and can be written in the matrix-exponential form
\begin{equation}
\begin{pmatrix}
\boldsymbol{\psi}(\xi) \\[8pt]
\boldsymbol{\psi}^\prime(\xi)
\end{pmatrix}=
\exp\left[\xi
\begin{pmatrix}
0 & \mathcal{I}\\
-\mathcal{Q} & 0
\end{pmatrix}
\right]
\begin{pmatrix}
\boldsymbol{\psi}(0)\\[8pt]
\boldsymbol{\psi}^\prime(0)
\end{pmatrix}.
\label{eq:matrix_form}
\end{equation}

It is, however, more convenient to treat Eq.~\eqref{eq:second_order_ODE} directly. In the scalar case ($N=1$), the solution has the familiar form
\begin{equation}
\psi(\xi)=\cos(\sqrt{\mathcal{Q}}\,\xi)\psi(0)
+\frac{1}{\sqrt{\mathcal{Q}}}\sin(\sqrt{\mathcal{Q}}\,\xi)\psi^\prime(0).
\label{eq:solution_scalar}
\end{equation}
We now show that the solution of the system \eqref{eq:second_order_ODE} for ($N>1$) has an analogous structure. To this end, we introduce the matrix-valued functions
\begin{equation}
\boldsymbol{\Psi}_1(\xi)=\cos(\sqrt{\mathcal{Q}}\,\xi), \quad
\boldsymbol{\Psi}_2(\xi)=\frac{1}{\sqrt{\mathcal{Q}}}\sin(\sqrt{\mathcal{Q}}\,\xi),
\end{equation}
which are entire functions of $\xi$ defined through their convergent power-series expansions. Then the vector-valued function
\begin{equation}
\boldsymbol{\psi}(\xi)=\boldsymbol{\Psi}_1(\xi)\,\mathbf{a}
+\boldsymbol{\Psi}_2(\xi)\,\mathbf{b}
\end{equation}
satisfies Eq.~\eqref{eq:second_order_ODE} for arbitrary constant vectors $\mathbf{a}$ and $\mathbf{b}$. Identifying $\mathbf{a}=\boldsymbol{\psi}(0)$ and $\mathbf{b}=\boldsymbol{\psi}^\prime(0)$, we conclude that Eq.~\eqref{eq:solution_scalar}, with $\mathcal{Q}$ interpreted as a matrix and $\boldsymbol{\psi}$ as a vector, provides the general solution of Eq.~\eqref{eq:second_order_ODE}.

Differentiating Eq.~\eqref{eq:solution_scalar}, comparing the result with Eq.~\eqref{eq:matrix_form}, and using the uniqueness of the solution, we finally obtain the explicit representation
\begin{equation}
\exp\left[
\xi
\begin{pmatrix}
0 & \mathcal{I}\\
-\mathcal{Q} & 0
\end{pmatrix}
\right]=\begin{pmatrix}
\cos(\sqrt{\mathcal{Q}}\,\xi) &
\dfrac{1}{\sqrt{\mathcal{Q}}}\sin(\sqrt{\mathcal{Q}}\,\xi) \\[8pt]
-\sqrt{\mathcal{Q}}\sin(\sqrt{\mathcal{Q}}\,\xi) &
\cos(\sqrt{\mathcal{Q}}\,\xi)
\end{pmatrix}.
\end{equation}
Further details and a rigorous mathematical justification can be found in Ref.~\cite{Jakubovich_1975}.


\section{Interface Conditions in the Circular Basis}
\label{app:interface}
\renewcommand{\theequation}{D\arabic{equation}}
\setcounter{equation}{0}

In this Appendix, we derive the interface conditions for the circularly polarized field components directly from Maxwell's equations and establish their consistency with the transfer-matrix, Hill-equation, and Kronig--Penney formulations developed in the main text. Particular attention is paid to the distinction between discontinuities of the chirality parameter and singular dielectric contributions.

Consider a planar interface at $z=z_j$ separating two homogeneous chiral media with constitutive parameters $(\varepsilon_j,\mu_j,\kappa_j)$ and $(\varepsilon_{j+1},\mu_{j+1},\kappa_{j+1})$. In the absence of free surface charges and currents, the tangential components of the electric and magnetic fields are continuous:
\begin{equation}
\mathbf{E}_t(z_j^-)=\mathbf{E}_t(z_j^+),
\qquad
\mathbf{H}_t(z_j^-)=\mathbf{H}_t(z_j^+).
\label{eq:BC_cartesian_app}
\end{equation}
For normal incidence, the tangential components are $(E_x,E_y)$ and $(H_x,H_y)$.

Passing to the circular basis defined in Eq.~\eqref{eq:circular}, these conditions become
\begin{equation}
\begin{split}
E_\pm(z_j^-)&=E_\pm(z_j^+),\\
H_\pm(z_j^-)&=H_\pm(z_j^+).
\end{split}
\label{eq:BC_circular_app}
\end{equation}

In a chiral (Pasteur) medium, the circular field components satisfy the first-order Maxwell system~\eqref{eq:CP},
\begin{align}
\frac{\mathrm{d}E_\pm}{\mathrm{d}z}
&=\pm ik\kappa E_\pm\mp k\mu H_\pm,
\label{eq:first_E_app}\\
\frac{\mathrm{d}H_\pm}{\mathrm{d}z}
&=\pm ik\kappa H_\pm\pm k\varepsilon E_\pm.
\label{eq:first_H_app}
\end{align}
From Eq.~\eqref{eq:first_E_app}, the magnetic field can be expressed in terms of the electric field and its derivative:
\begin{equation}
H_\pm=
\mp\frac{1}{k\mu}
\left(
\frac{\mathrm{d}E_\pm}{\mathrm{d}z}
\mp ik\kappa E_\pm
\right).
\label{eq:H_from_E_app}
\end{equation}

Applying the continuity of $H_\pm$ at $z=z_j$ yields
\begin{equation}
\begin{split}
&\frac{1}{\mu_j}
\left[
E_\pm'(z_j^-)
\mp ik\kappa_j E_\pm(z_j^-)
\right]\\
&=
\frac{1}{\mu_{j+1}}
\left[
E_\pm'(z_j^+)
\mp ik\kappa_{j+1}E_\pm(z_j^+)
\right],
\end{split}
\label{eq:general_interface}
\end{equation}
where primes denote differentiation with respect to $z$.

Together with the continuity condition
\begin{equation}
E_\pm(z_j^-)=E_\pm(z_j^+),
\label{eq:E_cont_app}
\end{equation}
Eq.~\eqref{eq:general_interface} provides the exact electromagnetic matching conditions for arbitrary piecewise-constant permittivity, permeability, and chirality.

For spatially uniform permeability, $\mu_j=\mu_{j+1}=\mu$, the matching conditions reduce to
\begin{equation}
E_\pm'(z_j^+)-E_\pm'(z_j^-)
=\pm ik(\kappa_{j+1}-\kappa_j) E_\pm(z_j).
\label{eq:jump_E}
\end{equation}
Equation~\eqref{eq:jump_E} coincides with Eq.~\eqref{eq:interface_jump} of the main text. The discontinuity of the ordinary derivative is determined by the chirality contrast and does not represent an independent electromagnetic scattering potential at normal incidence.

To establish the connection with the Hill-equation formulation, we recall the generalized Liouville transformation~\eqref{eq:Liouville_full},
\begin{equation}
E_\pm(z)=
\sqrt{\mu(z)}
\exp\left[
\pm ik\int_0^z\kappa(\zeta)\,\mathrm{d}\zeta
\right]\psi_\pm(z).
\end{equation}
For smoothly varying material parameters, differentiation gives
\begin{equation}
\begin{split}
E_\pm'(z)
={}&
\sqrt{\mu(z)}
\exp\left[
\pm ik\int_0^z\kappa(\zeta)\,\mathrm{d}\zeta
\right]\\
&\times
\left[
\psi_\pm'(z)
+\frac{\mu'(z)}{2\mu(z)}\psi_\pm(z)
\pm ik\kappa(z)\psi_\pm(z)
\right].
\end{split}
\label{eq:app_interface_Liouville}
\end{equation}

For piecewise-constant material parameters, the interface conditions must instead be formulated using the one-sided limits of the fields within the adjacent homogeneous layers. In each layer, the permeability is constant, so Eq.~\eqref{eq:app_interface_Liouville} simplifies to
\begin{equation}
E_\pm'(z)\mp ik\kappa_j E_\pm(z)
=
\sqrt{\mu_j}
\exp\left[
\pm ik\int_0^z\kappa(\zeta)\,\mathrm{d}\zeta
\right]\psi_\pm'(z),
\label{eq:app_covariant_relation}
\end{equation}
for $z_j<z<z_{j+1}$.

The phase factor in the Liouville transformation is continuous across an interface at which $\kappa(z)$ has a finite jump. Consequently, continuity of the physical electric field implies
\begin{equation}
\sqrt{\mu_j}\,\psi_\pm(z_j^-)
=
\sqrt{\mu_{j+1}}\,\psi_\pm(z_j^+).
\label{eq:app_transformed_field}
\end{equation}
Similarly, substituting Eq.~\eqref{eq:app_covariant_relation} into the magnetic-field matching condition~\eqref{eq:general_interface} gives
\begin{equation}
\frac{\psi_\pm'(z_j^-)}{\sqrt{\mu_j}}
=
\frac{\psi_\pm'(z_j^+)}{\sqrt{\mu_{j+1}}}.
\label{eq:jump_psi}
\end{equation}

Equations~\eqref{eq:app_transformed_field} and \eqref{eq:jump_psi} constitute the matching conditions for the Liouville-transformed functions $\psi_\pm$ in a piecewise-homogeneous medium. They show that the transformed field and its derivative are generally discontinuous when the permeability changes across an interface.

For equal permeabilities, $\mu_j=\mu_{j+1}=\mu$, these conditions simplify to
\begin{equation}
\begin{split}
\psi_\pm(z_j^-)&=\psi_\pm(z_j^+),\\
\psi_\pm'(z_j^-)&=\psi_\pm'(z_j^+).
\end{split}
\label{eq:app_F_continuity}
\end{equation}
Thus, for constant permeability, the Liouville-transformed field and its first derivative remain continuous across an ordinary interface, even when the chirality parameter is discontinuous. This result is consistent with the chirality-independent scalar wave equation obtained in Sec.~\ref{sec:derivation}.

We now consider the additional matching conditions arising from a singular dielectric sheet, as introduced in the Kronig--Penney model of Sec.~\ref{sec:KP_gauge_covariant}. For uniform permeability, a dielectric sheet located at $z=z_j$ with integrated permittivity contrast $\sigma$ produces the derivative discontinuity
\begin{equation}
\begin{split}
E_\pm'(z_j^+)-E_\pm'(z_j^-)
={}&\pm ik(\kappa_{j+1}-\kappa_j)E_\pm(z_j)\\
&-k^2\mu\sigma E_\pm(z_j).
\end{split}
\label{eq:app_delta_interface}
\end{equation}
while the physical electric field remains continuous,
\begin{equation}
E_\pm(z_j^-)=E_\pm(z_j^+).
\label{eq:app_delta_E_continuity}
\end{equation}

The first term in Eq.~\eqref{eq:app_delta_interface} originates from the discontinuity of chirality and is identical to the contribution in Eq.~\eqref{eq:jump_E}. The second term is associated with the singular dielectric response and represents the actual scattering contribution.

Applying the Liouville transformation to these conditions gives
\begin{equation}
\psi_\pm(z_j^-)=\psi_\pm(z_j^+),
\label{eq:app_delta_psi_continuity}
\end{equation}
and
\begin{equation}
\begin{split}
\psi_\pm'(z_j^+)-\psi_\pm'(z_j^-)
=-k^2\mu\sigma\psi_\pm(z_j).
\end{split}
\label{eq:app_delta_psi_jump}
\end{equation}
These conditions coincide with the matching conditions used to construct the Kronig--Penney interface matrix~\eqref{eq:KP_interface_matrix}.

The comparison demonstrates the different physical roles of chirality discontinuities and dielectric delta-function sheets. A jump in the chirality parameter contributes to the derivative matching condition for the physical electric field, but this contribution is eliminated exactly by the helicity-dependent phase transformation. By contrast, a singular dielectric sheet produces a finite discontinuity of the derivative of $\psi_\pm$ and therefore generates genuine electromagnetic scattering.

Thus, the electromagnetic interface conditions are consistently expressed in terms of the physical circular field components $E_\pm$ and the Liouville-transformed functions $\psi_\pm$. For uniform permeability, ordinary chirality interfaces preserve the continuity of $\psi_\pm$ and $\psi_\pm'$, whereas dielectric delta-function sheets introduce a derivative jump proportional to their integrated permittivity contrast. These results establish the consistency of the transfer-matrix, Hill-equation, and gauge-covariant Kronig--Penney formulations.

\bigskip

\bibliography{chirality}

\end{document}